# PVDF/Ag-based Flexible and Multifunctional Pressure Sensors with Dynamic Energy Harvesting Capability

Sourav Patranabish[1,a], Kaustav Jit Bora[1], and Aloka Sinha[1*]

[1]Department of Physics, Indian Institute of Technology Delhi, Hauz Khas, New Delhi, India, 110016

[a] *Current Address* – Shaping Matter Lab, Faculty of Aerospace Engineering, Delft University of Technology, Kluyverweg 1, 2629 HS Delft, The Netherlands. souravpatranabish@gmail.com

Corresponding Author Email: aloka@physics.iitd.ac.in

## Abstract

In the pursuit of next-generation wearable and self-powered electronic systems, flexible pressure sensors (FPSs) are essential for real-time human-machine interaction and environmental monitoring. Here, we present multifunctional poly(vinylidene fluoride) (PVDF)-based FPSs that combine capacitive and resistive pressure sensing with simultaneous piezoelectric energy harvesting. Devices were fabricated by a simple, scalable, and cost-effective spin-coating route, where silver (Ag) particles were incorporated to enhance the overall electrical conductivity, interfacial polarization, and electroactive β-phase formation in PVDF. The fabricated sensors demonstrated sensing across a wide range, with capacitive and resistive sensitivities of 93 $kPa^{-1}$ and 29 $kPa^{-1}$, respectively, while detecting ultralow forces down to $\sim 5 \times 10^{-4}$ N and sustained pressures up to ~1.03 MPa. The incorporation of Ag particles improved the resistive sensing and piezoelectric performances (open-circuit voltages, $V_{OC}$ ~ 8 $V_{PP}$ and short-circuit currents, $I_{SC}$ ~ 22 µA) under periodic mechanical excitation. X-ray diffraction analysis confirmed the abundance of β- and γ-phases responsible for improved electromechanical conversion in the films. The enhanced output is attributed to β-phase stabilization, increased dipole polarization, efficient interfacial charge transport, and localized Maxwell-Wagner-Sillars type polarization in the PVDF-Ag composite. The fabricated devices could efficiently charge capacitors and power commercial 7-segment LCD panels with gentle finger taps, demonstrating practical applicability for low-power portable electronics

# 1. Introduction

In the rapidly evolving field of sensing technology, flexible pressure sensors (FPSs) have attracted a lot of attention because of their numerous advantages, which include low cost, high ductility, lightweight, easy fabrication, and biocompatibility [1–3]. Flexible display panels [4], electronic skins [5, 6], wearable sensors [7–9], structural health monitoring [10, 11], robotics [12], and astronautics [13, 14] are a few of the application examples where these sensors have shown enormous promise. The performance of FPSs largely depends on the properties of the material being used, and current research is exploring alternatives for traditionally used metallic sheets [2]. Although organic polymers, carbon nanotubes, graphene, and bionic fibres have demonstrated promise among the several materials being studied, issues including environmental effects and production challenges still exist [2, 15–20]. The most explored categories of pressure sensors are piezoelectric, resistive, and capacitive sensors, where each have their own advantages [1–3, 12]. Piezoelectric sensors can transform mechanical energy into electrical energy, which is unique and essential in today's energy landscape because these devices can power themselves [3, 21]. Perovskite-based inorganic piezoelectric materials such as lead zirconate titanate (PZT) and barium titanate ($BaTiO_3$) offer strong piezoelectric response, but due to toxicity and lack of flexibility, their application in wearable electronics is limited [3]. Researchers have developed flexible pressure sensors that leverage piezoelectric, piezo-resistive, piezo-capacitive, and triboelectric mechanisms, each excelling in a distinct element of force sensing and hence suited for a wide range of specialized applications [12, 22, 23].

Polyvinylidene fluoride (PVDF) has emerged as a favourable material for FPSs because of its flexibility, durability, inherent piezoelectricity, and ease of integration into wearable electronic devices [24]. PVDF is a semicrystalline material that possesses a variety of crystalline phases, among which the electroactive $\beta$-phase is of particular interest because of its superior ferroelectric properties. It exhibits significant ferro- and piezo-electricity due to alignment of the $C-F_2$ dipoles in an all-trans (TTTT) conformation, allowing the dipoles to align perpendicularly to the polymer chains [24, 25]. In contrast, the nonpolar $\alpha$ phase, moderately polar $\gamma$ and $\delta$ phases have less favourable properties, where the α-phase often forms due to the random, tangled orientation of the polymer chains in pristine PVDF. The piezoelectric properties of the β-phase have motivated several techniques for attaining higher β content in PVDF, including high electric fields, mechanical stretching, and electrospinning [24, 25]. Generally, however, such techniques are energy-intensive and expensive, with additional complexity in the fabrication processes. On the other hand, spin-coating of PVDF films is simple and cost-effective in obtaining well-oriented β-polymorphs [26]. Hence, the spin-coated PVDF-based FPSs are suitable for applications necessitating flexible, high-performance, and cost-effective sensors.

In recent years, a wide range of external fillers, including CuS/reduced graphene oxide (RGO), $BaTiO_3$ nanoparticles (NPs), PZT, ZnO, $NaNbO_3$/RGO, $Bi_2Al_4O_9$/RGO, $Er^{+3}/Fe^{+3}$ ions, and a combination of $BaTiO_3$ and $CoFe_2O_4$ NPs, have been extensively integrated into the PVDF matrix to significantly improve its ferroelectric and piezoelectric properties [24]. Apart from these, various forms of silver (Ag) such as, NPs, nanowires (NWs) and nanorods (NRs) can also present various advantages when used as fillers in the PVDF matrix [25]. Doping with Ag particles can significantly enhance the conductivity, facilitating pathways for the generated piezoelectric excitons to reach the harvesting electrode with ease [25, 27]. It is particularly useful in achieving greater energy throughout from a material point of view. Moreover, due to the conductive nature of Ag, the bulk resistance of the PVDF-based composite will decrease, adding additional functionality for resistive sensing material to the PVDF-Ag composite. An effective and robust design that is employed in flexible sensors is the capacitive sensing technology [28, 29]. These sensors detect the relative changes in capacitance caused by any external influence, such as proximity to charged objects, materials of different permittivity or mechanical stresses. Generally, conductive polymers and elastomers with patterned electrodes are used to make such sensors [28]. Similarly, piezoresistive pressure sensors utilize stress-strain-induced changes in the material resistance, which serve as a marker for detecting relative changes in pressure or force [28, 30]. Resistive sensors offer ease of construction, durability, and good dynamic range, making them suitable for a variety of applications, while capacitive sensors provide high sensitivity and are less affected by environmental conditions, allowing for precise measurements.

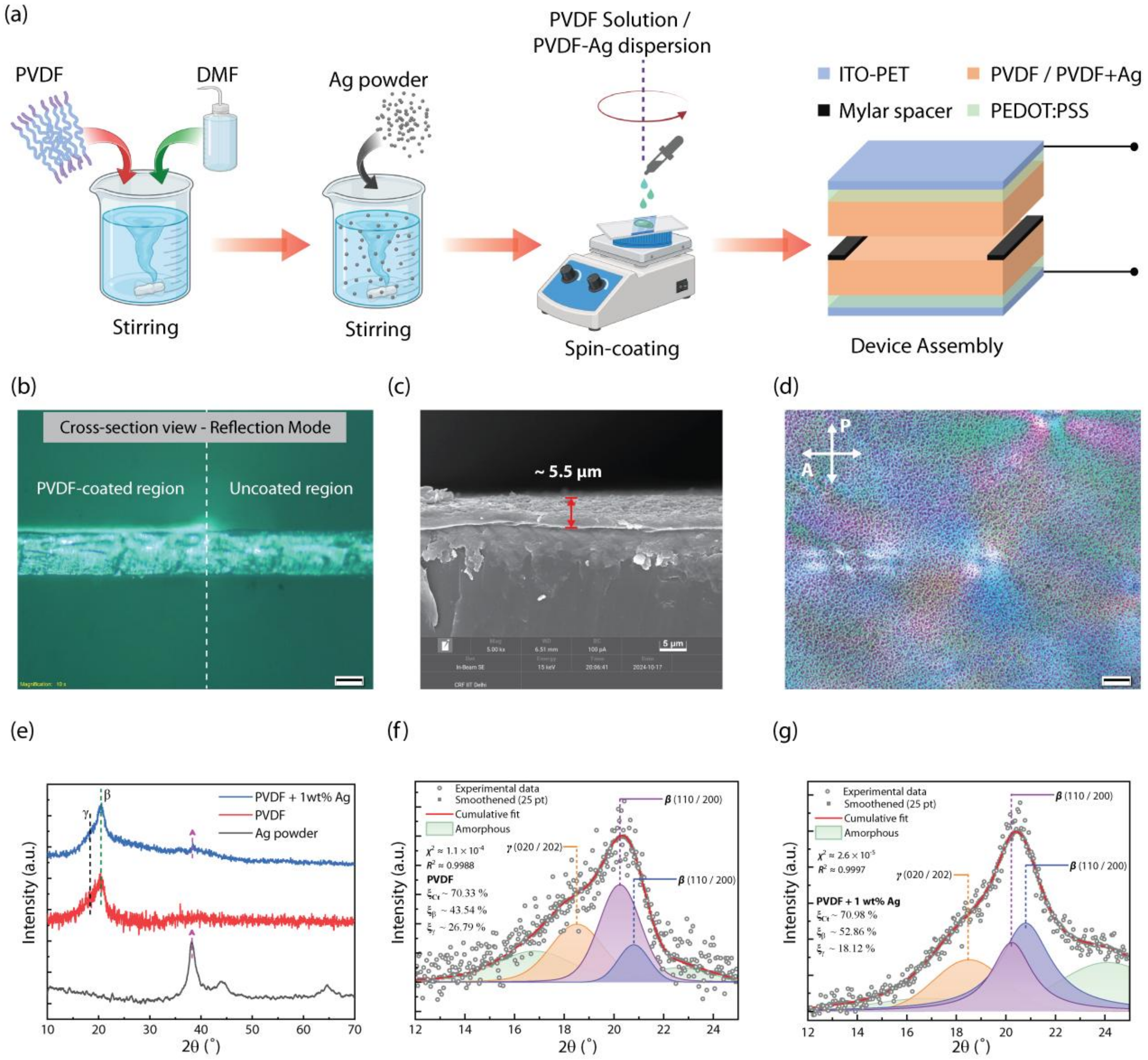

Figure 1. (a) Schematic of the fabrication process of the pressure sensors involving preparation of Ag-dispersed PVDF solution, and spin-coating on the ITO-PET or PEDOT:PSS coated ITO-PET substrate, and illustration of the device assembly showing different components denoted by the colour codes; (b) Optical micrographs of the spin-coated PVDF film on ITO-PET substrate: cross-section view of the deposited film in reflection-mode, and (c) Cross-section FESEM image of double-layer PVDF coated on ITO-PET substrate; marked with a red arrow (thickness ~ 5.5 µm), (d) Transmission-mode birefringent texture recorded under POM. (e) XRD plots of the spin-coated PVDF film, PVDF + 1wt% Ag composite film and the Ag powder in the range of 10°-70°; (f,g) Deconvoluted XRD profiles of the films in the range of 12°–25°.

Although widely studied, most FPSs rely on single sensing mechanisms (e.g., capacitive, resistive or piezoelectric) where each has distinct limitations. Capacitive sensors offer high sensitivity but suffer from spacing inconsistencies and complex fabrication challenges [31]. Resistive sensors are simple but face thermal drift and expansion issues [32]. Similarly, piezoelectric sensors excel in dynamic sensing but struggle to detect static and low pressures [33, 34]. Again, with the growing demand for wireless and sustainable electronics, self-powered sensors have become increasingly important [35]. To address these limitations, we report a hybrid, scalable approach integrating capacitive and resistive sensing with a piezoelectric polymer and simultaneous energy harvesting capabilities in a single, low-cost device. We fabricated PVDF-based spin-coated pressure sensors separated by definite Mylar spacer units that leverage variable (flexible) separation distance and strain-induced changes in the capacitance when acted upon by external forces as small as $5 \times 10^{-4}$ N (section II: A–D). The devices demonstrate significant capacitive sensitivity and performance, and are also capable of performing as resistive pressure-sensing units whose performance is enhanced upon doping with Ag particles (section III: A–B). More importantly, the devices can also harvest mechanical energy *via* piezoelectric and triboelectric mechanisms (section III:C), making them suitable for applications where self-powered and flexible pressure and force sensors are required.

# 2. Experimental Details

## 2.1. Materials

Poly(vinylidene fluoride) (PVDF) pellets ($M_w$ ~275000, $M_n$ ~ 107000), N,N′-dimethylformamide (DMF, anhydrous, 99.8%), silver (Ag) powder [Item code: 85131] and Poly(3,4-ethylenedioxythiophene)-poly(styrenesulfonate) PEDOT:PSS) were purchased from Sigma-Aldrich, USA and used as received. Indium tin oxide (ITO)-coated polyethylene terephthalate (PET) sheets (thickness ~ 0.175 mm and resistivity ~ 20-30 Ohm-cm) were procured from Macwin India. The ITO layer thickness was measured at around 70 nm using atomic force microscopy (AFM). The obtained AFM height profiles are shown in SI Fig. S1.

## 2.2. Preparation of Ag-doped PVDF composite

PVDF pellets were first dissolved in DMF at 12% w/v ratio and stirred at 800 RPM for 2 hrs. at 50°C using a magnetic stirrer until an optically isotropic and transparent solution was obtained (Fig. 1a). To prepare the Ag-doped composite, Ag powder was added to the PVDF solution at 1wt% concentration and stirred at 800 RPM for another 8 hrs. at 50°C such that a uniform dispersion without precipitation was obtained (step-by-step schematic in SI Fig. S2).

## 2.3. Device Fabrication

A variety of devices were fabricated with pristine PVDF and Ag-doped PVDF solutions mainly categorized based on the additional PEDOT:PSS coating over the ITO electrodes (with and without) and *Mylar* spacers of thicknesses 25μm and 43μm. Thirteen different device configurations were investigated, as summarized in Table 1. For each configuration, at least two independent specimens were fabricated following the same processing and assembly conditions and subsequently tested. Among these, ITO-coated PET sheets were used as the primary substrate for five devices. For the other devices, the PEDOT:PSS conducting polymer was spin-coated over the ITO-coated PET sheets (@ 2000 RPM for 30 seconds and dried in an oven at 120 °C for 30 mins) before use. For pristine PVDF-based devices, the coated substrates were cut in desired dimension and the solution was spin-coated @ 4000 RPM for 30 seconds at room temperature for single-layer deposition. The coated sheets were then cured in an oven at 80 °C for ~ 1 hr. For double-layer deposition, the same process was repeated on top of the cured single-layer surface. For the Ag-doped PVDF-based devices, a similar methodology was taken up. For spin-coating on the flexible ITO-PET substrates, they were first mounted and fixed on a glass slide for stability. Electrical connections were made on each substrate using silver paste and copper tape. The devices were assembled by aligning similar substrates with their coated surfaces facing each other, and using Mylar spacers at the edges to keep them separated. Finally, the whole structure was firmly encapsulated using Kapton tape (thickness: 98 ± 1 μm; *Myjor Ltd.*) for electrical isolation and compactness (step-by-step fabrication and device cross-section schematics in SI Fig. S2 and S3).

**Table 1.** Specifications And Details of the Fabricated Devices

| *Device* | Material | Number of Layers on each substrate | Mylar Spacer thickness (μm) | PEDOT:PSS coating (on top of the electrode) | Area (cm × cm) |
| --- | --- | --- | --- | --- | --- |
| **1** | PVDF | 1 | 25 | No | 3.25 × 3.1 |
| **2** | | 2 | 25 | | |
| **3** | | | 43 | | |
| **4** | | 1 | 25 | Yes | 3.1 × 3 |
| **5** | | | 43 | | |
| **6** | | 2 | 25 | | |
| **7** | | | 43 | | |
| **8** | PVDF + 1wt% Ag | 1 | 43 | No | 2.8 × 2.5 |
| **9** | | 2 | 43 | | |
| **10** | | 1 | 25 | Yes | 2.9 × 2.5 |
| **11** | | | 43 | | |
| **12** | | 2 | 25 | | |
| **13** | | | 43 | | |

## 2.4. Characterization Techniques and Device Performance Measurements

The optical micrographs were recorded using an Olympus BX-51P polarizing optical microscope (POM). For transmission mode, the samples were placed between a crossed polarizer-analyzer assembly. The ITO electrode thickness was measured using a Bruker Dimension Icon AFM. X-ray diffraction (XRD) measurements for structural analysis of the fabricated films were performed using a Rigaku Ultima –IV X-ray diffractometer, with a step size of 0.02°. The surface morphology of the deposited films was analyzed by a TESCAN Magma LMU field-emission scanning electron microscope (FESEM). The film thicknesses were assessed using cross-sectional FESEM. For dielectric measurements of the devices, an Agilent E4980A precision LCR meter was used.

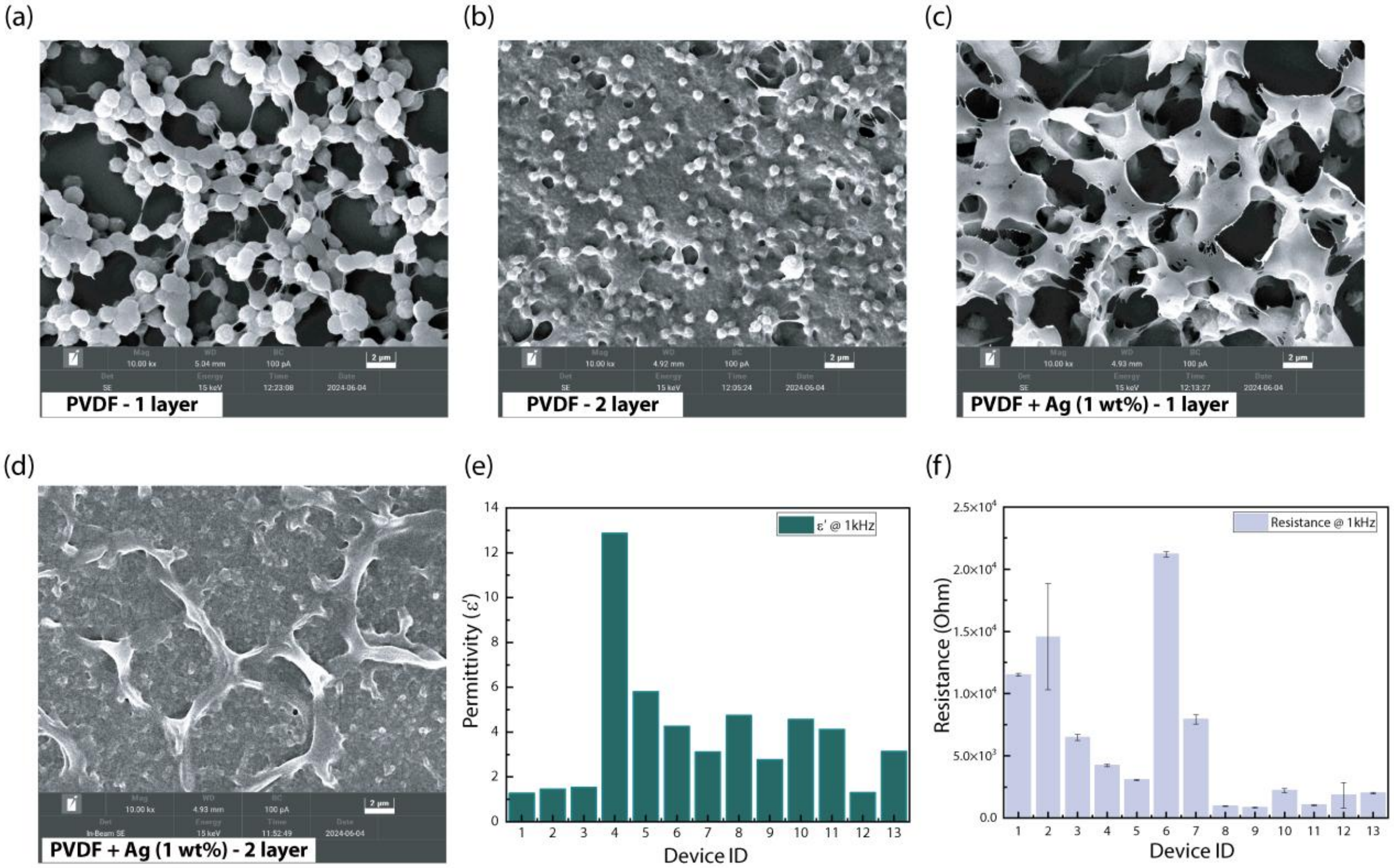

Figure 2. FESEM images of spin-coated films of (a) single-layer PVDF, (b) double-layer PVDF, (c) single-layer PVDF + 1wt% Ag, and (d) double-layer PVDF + 1wt% Ag. The scale bars indicate 2 μm; (e) dielectric permittivity ($\varepsilon'$), and (f) resistance (R) of the fabricated devices at 1kHz.

For analyzing the pressure-sensing capabilities of the devices, the time-dependent capacitance (C) was recorded using the same LCR meter employing a measuring voltage of 1V and frequency 1kHz, while the devices were simultaneously loaded and unloaded with external standard laboratory weights ranging from ~200 mg to ~500 g (representative schematic in SI Fig. S4). The energy harvesting performance of the fabricated devices was recorded in terms of open-circuit output voltage ($V_{OC}$) using a digital storage oscilloscope (DSO) (Tektronix TPS2024). The motorized test setup for these measurements, which can repeatedly impart force on the device is described elsewhere [24]. All the measurements were performed at room temperature [Schematic flow-chart in SI Fig. S5]. For each device configuration, measurements were performed on at least two independently fabricated specimens. The time-dependent curves presented herein correspond to representative individual specimens, whereas quantitatively derived sensing parameters, such as resistance, sensitivity, rise time, and fall time, are reported as the mean values obtained from the independently fabricated specimens.

# 3. Results and Discussion

## 3.1. Characterization of the spin-coated PVDF and composite films

To ascertain an idea about the deposited PVDF film thickness (single-layer), a cross-section of the coated substrate was analyzed under the polarization optical microscope in the reflection mode (Fig. 1b). Although the film coating was visible, the average film thickness could not be estimated very well because of the resolution limit, especially for the single-layer PVDF coating. Therefore, a cross-section FESEM imaging of all the films was performed to estimate the thickness of the deposited films. A representative image of the double-layer PVDF on the ITO substrate is shown in Fig. 1c, where the PVDF coating is marked with a red arrow for visual guidance. The cross-section FESEM images of other substrates are presented in SI Fig. S6. The estimated thickness of the films is as follows: (i) single-layer PVDF ~ 3.4 µm, (ii) double-layer PVDF ~ 5.5 µm, (iii) single layer of PVDF+ 1wt% Ag ~ 5.9 µm, and (iv) double-layer PVDF + 1 wt% Ag ~ 8.9 µm. The texture of the deposited films was also checked using the POM in transmission mode and between a crossed polarizer-analyzer assembly (Fig. 1d). Large polymer networks of PVDF with appreciable birefringent colour were observed against the ITO-PET substrate background, indicating the formation of significant crystallite domains of PVDF. Generally, such birefringence is indicative of polar β-phase formation; desired for piezoelectric functionality [24]. However, the birefringence could also be attributed partially to the PET substrate and any strain-induced changes in the substrate material [36]. The XRD patterns of pristine and Ag-incorporated PVDF films are shown in Fig. 1e. To minimize the substrate interference (refer to SI Fig. S7), the deposited films were first peeled off the PET substrate before measurements. Deconvolution of the XRD spectra (Fig. 1 f,g)) reveals that the broad peak at $2\theta = 20.5°$ originates from two overlapping peaks at 20.25° and 20.8° [(110)/(200)], both attributed to the polar β-phase of PVDF [24, 37]. The peak at 18.5° corresponds to the $\gamma$-phase [24, 37–39], while the peak at 38.18° originates from the (111) plane of the cubic phase of the Ag-nanoparticles [40, 41]. Ag incorporation increased the $\beta$-phase crystallite content ($\xi_{\beta}$) from ~43.54% to ~52.86%, suggesting enhanced piezoelectric functionality. The detailed formula employed to deduce the $\xi_{\beta}$ is discussed in S8.

To examine the surface morphology of the spin-coated films, field-emission scanning electron microscopy (FESEM) was conducted using an accelerating voltage of 15 kV (Fig. 2 a-d). The pristine PVDF-based films exhibited well-connected and uniformly distributed small spherical domains (Fig. 2 a,b). These domains, known as spherulites, form due to the semi-crystalline nature of the host PVDF, with their nuclei typically located near the centre of each spherical structure [42]. The spherulite’s dimension is in the range of 1-2 μm, which is in coherence with the XRD observation of the growth of polar (β and $\gamma$) semicrystalline phases [24, 43]. After the addition of the Ag powder, the surface morphology changed significantly, manifesting “flake-like” and yet well-connected domains, possibly affecting the porosity of the films (Fig. 2 c,d) [44]. It is also to be noticed that in single-layer films, the morphology is porous and the porosity decreases appreciably due to denser packing of the polymer material when additional layers are added [45–47].

## 3.2. Dielectric studies, capacitive and resistive sensing performance of the fabricated devices

The frequency-dependent capacitance and dissipation factor (tan δ) measurements of the fabricated devices were performed at a testing voltage of 1V (Fig. 2 e). The obtained results are summarized in SI Fig. S9. The capacitance of the pristine PVDF-based devices lies in the range of a few tens to a few hundreds of pF. These values are ideal for the detection of minute relative changes in capacitance induced by external forces and activities [48–50]. Therefore, it dictates the suitability of these devices (1 to 7) in capacitive sensing applications. However, after Ag incorporation (devices 8 to 13), the capacitance initially increased in the low-frequency region but then decreased to ~ tens of pF when PEDOT: PSS-coated electrodes were introduced (devices 10 to 13). This is could be due to the increased conductivity of the devices rendered by Ag and PEDOT:PSS in a combined sense, facilitating pathways for charges to escape. The static permittivity values of the devices were evaluated at 1 kHz (evaluation frequency of pressure sensing performance), and the obtained results are shown in Fig. 2e. For pristine PVDF-based devices (1-3), the permittivity is found to be below 2, but increases significantly after PEDOT:PSS coating is introduced (devices 4-7). In case of the Ag-incorporated devices (8-13), the effect of PEDOT:PSS layer is not prominent, which might be due to the conductive pathways already facilitated by the Ag- particles [51, 52]. We also evaluated the values of resistance (R) of these devices at 1 kHz, and the results are presented in Fig. 2 f. It is clearly observed that for the pristine PVDF-based devices (1-7), the resistance values are several-fold higher than those of the Ag-incorporated devices (8-13). For the Ag-incorporated devices, the resistance values are ~ 2 kΩ and below, which is a direct consequence of conductive pathways facilitated by the metallic Ag-particles [53], as inferred from the dielectric observations. It also indicates that the Ag-incorporated devices may be suitable for resistive pressure sensing applications.

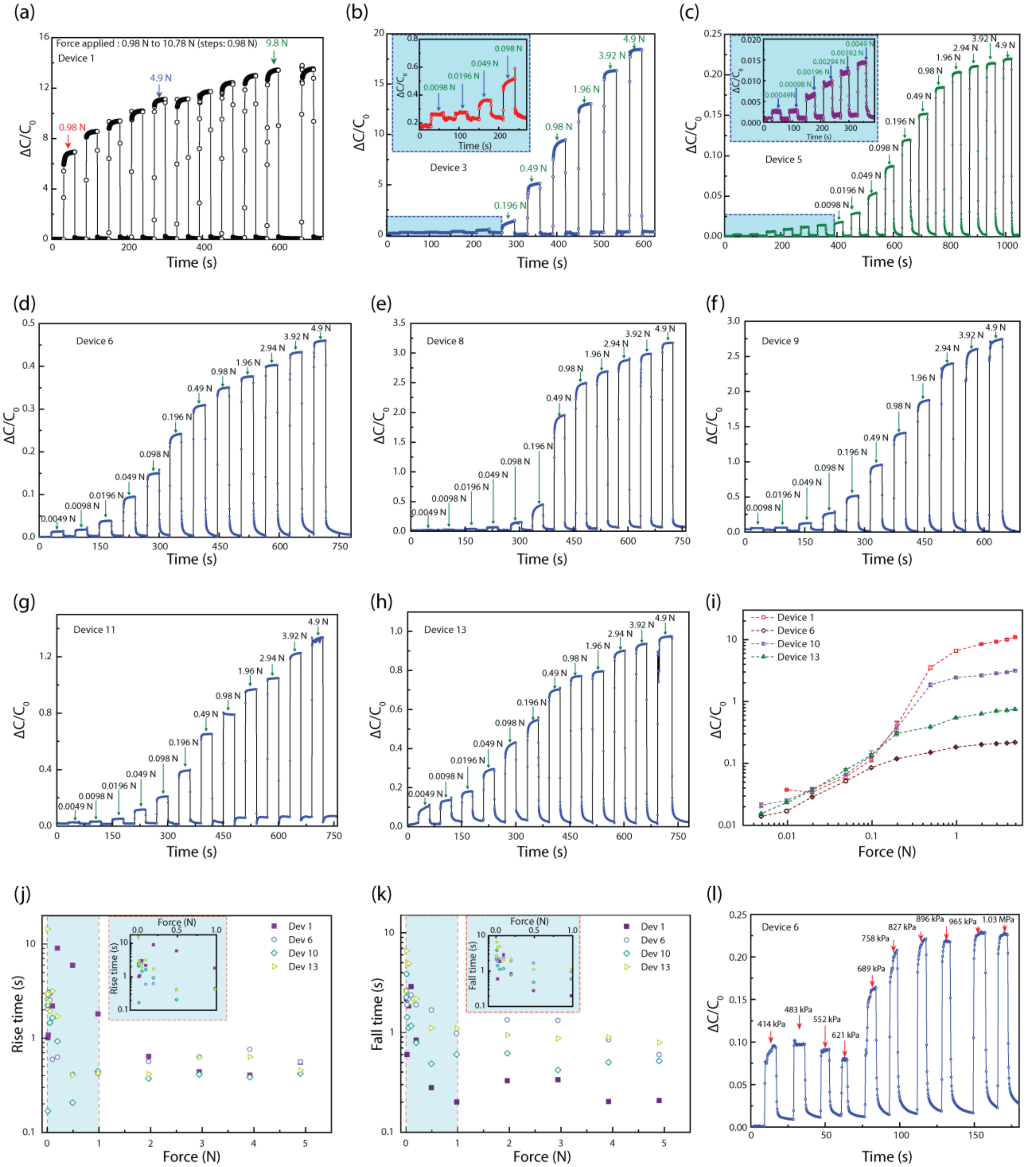

Figure 3. $\Delta C/C_0$ as a function of time for different applied forces on the fabricated device IDs: (a) 1, (b) 3, (c) 5, (d) 6, (e) 8, (f) 9, (g) 11, and (h) 13; (i) $\Delta C/C_0$ as a measure of the capacitive sensing performance, (j) rise-time and (k) fall-time of a few representative devices as a function of the different applied forces, and (l) $\Delta C/C_0$ as a function of time for device 6 when subjected to various external high-pressure loadings.

The capacitive sensing performances of the devices were evaluated by monitoring the static capacitance at 1kHz when subjected to external load masses varying in the range of ~ 50 mg to ~ 500 g. This corresponds to applied external forces between ~ $5 \times 10^{-4}$ N and ~ 5 N. The functioning of these sensors may involve contributions from multiple mechanisms, which we briefly discuss here. The device geometry is essentially a parallel plate capacitor, and the capacitance (C) is directly proportional to $(\varepsilon_r.A)/d$, where $\varepsilon_r$ is the relative dielectric permittivity, A is the area, and d is the thickness or separation distance between the two electrodes. The devices are flexible, and when an external force is applied, the capacitor is bent, the value of d changes spatially, and it is no longer uniform. The bending distortions can also change the overlap area (A), and it further introduces nonuniform electric field lines inside the capacitor. Moreover, the induced mechanical stress on the substrate and the film’s dielectric material may cause local stretching or compression, affecting the overall $\varepsilon_r$ [54]. The bending can also introduce fringing field effects due to larger exposed electrodes at the edges. As a result, when flexed or bent, a change in capacitance of the device can be measured. This change ($\Delta C$) can be quantified based on the magnitude of applied force or pressure, effectively forming the basis for force or pressure sensing with these devices [55, 56]. Also, as the coated polymer material, i.e. PVDF, manifests piezoelectric properties, local strains can induce charges in the material, affecting $\varepsilon_r$ and thereby modifying the capacitance. Hence, to quantify the performance of the fabricated devices, we measure the change in capacitance ($\Delta C$) with respect to its initial value ($C_0$). The ratio $\Delta C/C_0$ is then used as a performance marker for these devices. A few representative capacitive sensing responses are shown in Fig. 3 (others in SI Fig. S10 – S16, Video S1: device 1, and Video S2: device 6). We also calculate the sensitivity of the devices by taking into account the maximum $\Delta C/C_0$ per unit applied pressure, and the results are presented in SI Fig. S20. The sensitivity distributions were also statistically evaluated according to the active material composition and at representative applied forces of 0.098, 0.98, and 4.9 N (SI Fig. S21), revealing configuration dependent and force-dependent variation in the measured sensitivity. The device 3 reaches a sensitivity of ~ 93 $kPa^{-1}$ when acted upon by an external force of 0.098 N (Fig. 3b), which is much higher than most of the flexible capacitive pressure sensors reported in the literature [55, 56]. The other devices also manifest significant sensitivity ($>> 1\ kPa^{-1}$), and the sensitivity is much higher for small external forces below 1 N. These devices can sense forces as small as $5 \times 10^{-4}$ N (Fig. 3c), which is small and yet the fabrication is a one-step, easy and low-cost process.

The obtained $\Delta C/C_0$ values of a few representative device configurations at different externally applied forces are shown in Fig. 3i. In all cases, $\Delta C/C_0$ increases systematically with increasing applied force over the investigated range, although the magnitude and force dependence vary among the different device configurations. The logarithmic scale for force is used to clearly visualize the response over the broad range of applied forces. The response times of the devices were evaluated from the rise time (10% to 90%) and fall time (90% to 10%) at different applied forces (Fig. 3j-k). Considerable variation is observed among the different device configurations at small applied forces. However, both the response times and their spread decrease substantially with increasing force (Fig. S18a-b). To quantify this behaviour, the measurements were grouped into low-force (< 0.5 N) and high-force (≥ 0.5 N) regimes. For each device configuration, median rise and fall times were calculated separately within these two regimes and compared using a paired two-sided Wilcoxon signed-rank test. Across all the 13 configurations, the median rise time decreased from ~2.15 s at < 0.5 N to ~0.52 s above 0.5 N, while the median fall time decreased from ~1.35 s to ~0.50 s, respectively (Fig. S18c). Both these reductions were found to be statistically significant with $p < 0.001$. The relatively slower and more spread response at low forces is consistent with the smaller and more localized deformation of the flexible device structure, which results in a more gradual change in substrate separation as well as the capacitance. At higher forces, the larger deformation produces a faster and more clearly defined response. At very low forces, the capacitance change is small, and therefore the calculated rise and fall times are more influenced by small variations in manual loading of the standard weights and their settling. Also, the devices are capable of sensing instantaneous and large pressure changes. To demonstrate this, device 6 was subjected to very large applied pressure values up to ~1.03 MPa using a handheld pressure gun connected to a Nitrogen gas tank. The results are presented in Fig. 3d. Except for a couple of outliers at ~552 kPa and ~621 kPa, the device performed well in detecting the applied pressure with gradual and regular changes in $\Delta C/C_0$. These results demonstrate dynamic pressure sensing capabilities of the devices in a wide range [from ~ 2 Pa to ~ 1.03 MPa], from ultra-low, to low, and large pressure values. The flexibility of the fabricated devices is demonstrated in SI Fig. S23–S24, with a bending radius as small as 0.5 cm (1 cm diameter) and a twist angle of ~ 40°.

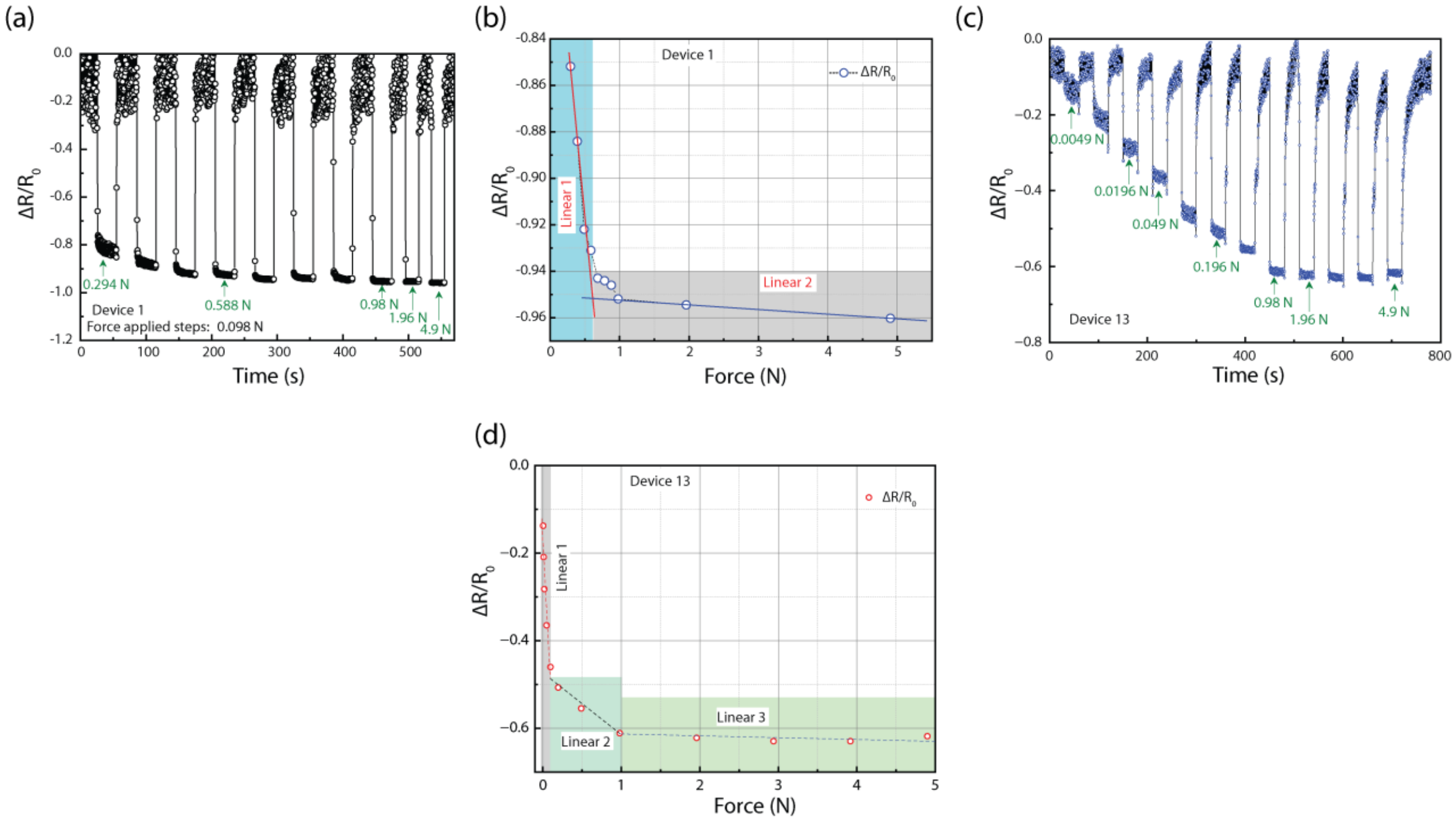

Figure 4. Resistive sensing performance and force-calibration curves for (a-b) device 1, and (c-d) device 13.

The results presented in Fig. 2f demonstrated that the device resistance decreased significantly after Ag particles were incorporated into the PVDF matrix. Thus, we explored resistive sensing with a couple of the fabricated devices, particularly device 1 and device 13. The results are presented in Fig. 4. For resistive sensing measurements, on loading with external forces, the resistance decreases due to reduced separation between the coated electrode substrates and also the formation of contacts when the deformation is significant. Therefore, we quantify the ratio of change due to resistance ($\Delta R$) to the device resistance in an undeformed state ($R_0$), i.e., $\Delta R/R_0$, as a performance marker for these devices. The $R_0$ values were ~ 14.2 kΩ and ~ 4.67 kΩ for devices 1 and 13, respectively. While device 1 demonstrates capabilities of performing resistive sensing, the changes in $\Delta R/R_0$ are only ~ 0.12 over a range of ~5 N of applied force. In contrast, for device 13, the changes in $\Delta R/R_0$ value were found to be slightly more than 0.6, which is nearly 5 times that of device 1 for the same range of externally applied force. It demonstrates that the fabricated devices acquire additional functionality of resistive force (and hence pressure) sensing after Ag-particle loading, facilitated by the low device resistance due to the availability of conductive pathways provided by these particles. The absolute values of sensitivity ($\Delta R/R_0$ per kPa) reached

~ 29 $kPa^{-1}$ for device 1 at smaller force loadings (~ 0.3 N), while it is ~ 1.97 $kPa^{-1}$ at a force loading of 4.9 N. In contrast, for device 13, it is around 0.01 $kPa^{-1}$ at ~ 4.9 N force loading, which reaches a maximum of 2 $kPa^{-1}$ at ~ 0.005 N. It is important to note that due to the lower $R_0$ and appreciable changes in $\Delta R/R_0$, device 13 might be more useful for applications limited to the small pressure region that deal with ultra-small forces (up to ~ 0.005 N). When used in conjunction, these two devices may cover a significantly wider range of applied forces. A comparison of the sensitivity of our devices with various other studies (including their geometry types) reported in the literature is presented in the supplementary table T1.

## 3.3. Energy harvesting with the fabricated sensing devices - Multifunctionality demonstration

The X-ray diffraction (XRD) analysis confirmed the presence of electroactive polar β- and γ-phases in both pristine PVDF and PVDF + 1 wt% Ag composite films, indicating their potential piezoelectric activity under external mechanical deformation. Accordingly, the fabricated devices were systematically evaluated for their self-powered energy harvesting capability under periodic mechanical excitation using a frequency-controlled motorized tapping setup. The generated electrical outputs were simultaneously monitored using a DSO, where the open-circuit voltage ($V_{OC}$) and short-circuit current ($I_{SC}$) responses were recorded. The corresponding results are presented in Fig. 5(a–g). Figure 5(a) compares the open-circuit voltage responses of all fabricated devices measured under an input frequency of ~5 Hz and an applied pressure of ~150 kPa. The pristine PVDF-based devices (Devices 1–7) generated output voltages up to ~3 $V_{PP}$, whereas the Ag-incorporated devices (Devices 8–13) exhibited significantly enhanced output responses with peak voltages reaching ~8 $V_{PP}$. The enhancement in the electrical output after Ag incorporation can be attributed to several synergistic mechanisms. First, Ag nanoparticles act as efficient nucleating centers that promote the formation of electroactive β-phase PVDF, as also supported by the structural characterization results (Fig. 1 f-g) [57,58]. The electrostatic interactions between Ag particles and the highly electronegative –$CF_2$ dipoles facilitate chain alignment into the all-trans (TTTT) conformation, thereby stabilizing the β-phase and enhancing dipole polarization. Secondly, the conductive Ag-particles improve charge separation and facilitate rapid charge transport pathways within the polymer matrix, resulting in higher output voltages [59]. In addition, localized interfacial polarization arising from Maxwell–Wagner–Sillars (MWS)-type effects at the Ag/PVDF interfaces further enhances the effective dipole alignment and polarization density within the composite [59,60]. The presence of metallic fillers also induces localized stiffness gradients around the nanoparticle interfaces, which can amplify deformation-induced polarization under external stress [61].

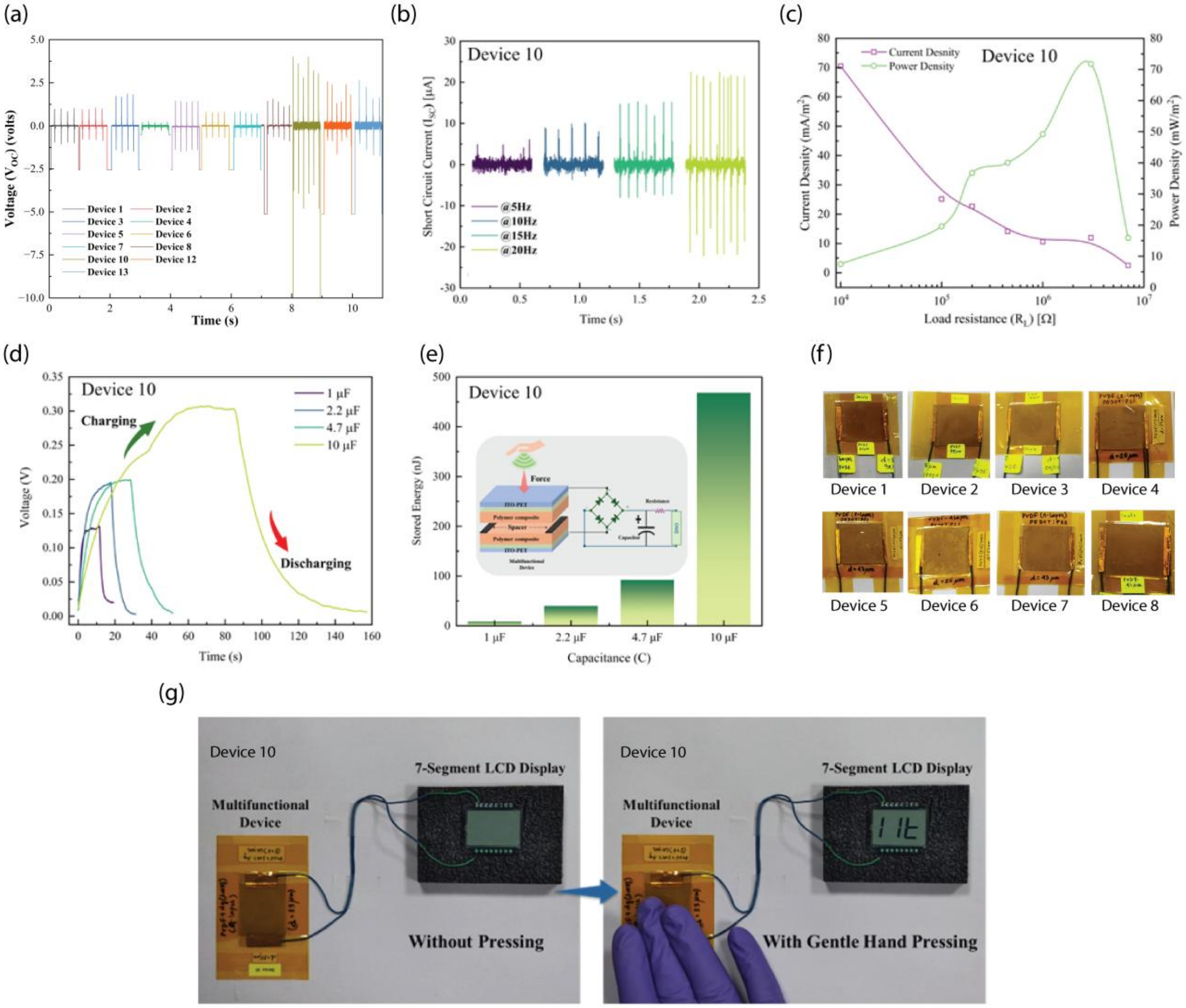

Figure 5. Energy harvesting performance evaluation. (a) Open circuit output voltage ($V_{OC}$) produced by the devices at ~5 Hz frequency and applied pressure of ~ 150 kPa; (b) Short circuit current ($I_{SC}$) at different tapping frequencies produced by device 10 (c) Current density and power density as a function of varying $R_L$; (d) Charging and discharging behaviour of the device when connected across capacitors of different capacitors; (e) Comparison of the total energy stored across the four different capacitors; (f) Photographs of the multifunctional pressure sensing devices with dynamic energy harvesting capability; (g) Snapshots demonstrating capability of the device powering 7-segment LCD display panel with gentle finger tapping.

Furthermore, the PEDOT:PSS interfacial layer may reduce the barrier potential at the electrode-active layer interface and improve charge extraction efficiency [62]. The combined influence of Ag nanoparticles and PEDOT:PSS therefore contributes significantly toward the enhanced electrical performance observed particularly for Device 10. It is important to note that the net electrical output generated under periodic mechanical excitation may contain contributions from both deformation-induced piezoelectric polarization and contact electrification. The presence of electroactive polar β- and γ-phase regions in the PVDF-based films supports a piezoelectric contribution under periodic compression and bending. At the same time, the spacers enable repeated approach, contact, and separation of the facing films during cyclic loading, and therefore a contribution from contact electrification cannot be entirely excluded [63]. However, the opposing surfaces are nominally identical, i.e., PVDF/PVDF or PVDF-Ag/PVDF-Ag, and were prepared under the same fabrication conditions. Therefore, the device does not incorporate a deliberately dissimilar triboelectric material pair. Contact electrification between nominally identical surfaces may still occur because of microscopic asymmetries in surface roughness, curvature, and local Ag distribution. Moreover, the PVDF-based coatings are adhered to the ITO/PET or PEDOT:PSS/ITO/PET electrodes. Hence, these buried interfaces do not undergo cyclic contact-separation and are not considered active triboelectric interfaces. Therefore, while the structural characteristics of the PVDF-based films support a piezoelectric contribution to the measured output, a contribution from same-material contact electrification cannot be fully excluded. Quantitative separation of these contributions would require dedicated mechanism-specific control devices and is beyond what can be resolved using the present device architecture.

Among all fabricated devices, Device 10 exhibited the optimum electrical performance and was therefore selected for detailed energy harvesting analysis. Fig. 5(b) shows the short-circuit current responses of Device 10 measured across a fixed external load resistance of 1 MΩ under varying tapping frequencies of 5, 10, 15, and 20 Hz. The device exhibited a gradual increase in ISC with increasing excitation frequency, reaching a peak current of ~22 µA at 20 Hz. The enhanced current response at higher frequencies can be attributed to the reduced contact duration ($\Delta t$), which effectively increases the instantaneous impact force and pressure exerted on the device. Under such conditions, a larger number of electroactive β-crystallites actively participate in the piezoelectric conversion process, thereby generating higher polarization charges. Moreover, frequent stress cycles promote faster charge generation and collection across the device, resulting in larger short-circuit currents. The relatively high current output obtained from Device 10, reaching values in the order of several tens of microamperes, is particularly noteworthy for flexible polymer-based self-powered systems. The enhanced conductivity introduced by Ag nanoparticles improves internal charge transport within the composite matrix, while the PEDOT:PSS layer facilitates efficient interfacial charge extraction at the ITO-coated PET electrode interface. These combined effects enable rapid electrical response even under high-frequency excitation, leading to the observed enhancement in $I_{SC}$.

The load resistance-dependent electrical characteristics of Device 10 are shown in Fig. 5(c), where both current density and power density were evaluated as a function of external load resistance ($R_L$). The current density gradually decreased with increasing load resistance due to reduced current flow through the external circuit. In contrast, the power density initially increased with $R_L$ and reached a maximum value of ~71.72 $mW.m^{-2}$ at an optimal load resistance of approximately 3 MΩ, after which it decreased at higher loads. The existence of an optimum external load resistance is characteristic of piezoelectric energy harvesting systems and reflects the impedance matching condition required for maximum power transfer.

To further investigate the practical energy storage capability of the multifunctional device, capacitor charging-discharging measurements were performed using capacitors of different capacitances (1 µF, 2.2 µF, 4.7 µF, and 10 µF) connected through a full-wave bridge rectifier circuit consisting of four 1N4007 diodes. The corresponding charging-discharging characteristics are presented in Fig. 5(d), while the equivalent circuit diagram and stored energy values are shown in Fig. 5(e). Under periodic mechanical excitation, the device successfully charged the capacitors up to saturation voltages of ~130 mV, ~194 mV, ~198 mV, and ~306 mV for capacitances of 1 µF, 2.2 µF, 4.7 µF, and 10 µF, respectively. The corresponding charging times were approximately ~12 s, ~19 s, ~28 s, and ~84 s. The charging-discharging is also demonstrated real-time in supplementary Video S3. The stored electrical energy (E) in the capacitors was estimated using:

$$E=\frac{1}{2}CV^2 \tag{1}$$

where C represents the capacitance, and V denotes the saturation voltage achieved during charging. Based on this relation, the calculated stored energies were ~8.45 nJ, ~41.4 nJ, ~92.1 nJ, and ~468 nJ for the 1 µF, 2.2 µF, 4.7 µF, and 10 µF capacitors, respectively. The ability to charge capacitors within relatively short durations demonstrates the feasibility of utilizing the fabricated multifunctional device for powering low-power portable electronic systems and transient energy storage applications. The fabricated devices and their corresponding physical appearances are shown in Fig. 5(f), highlighting the structural uniformity and flexibility of the prepared multifunctional systems. Finally, the practical applicability of Device 10 as a self-powered energy harvester was demonstrated by directly operating a commercial 7-segment liquid crystal display (LCD) panel, as shown in Fig. 5(g). Under gentle finger tapping (~0.2 N), the device generated sufficient electrical output to illuminate the LCD display, successfully displaying ‘IIt’ on the screen. This is also demonstrated in real-time in supplementary video S4. This demonstration confirms the potential of the PVDF + 1 wt.% Ag multifunctional composite device for next-generation self-powered sensing, wearable electronics, and portable energy harvesting applications.

**Table 2.** Comparison of the sensing performance of the devices with the studies reported in the literature.

| Sr. No. | Material | Sensitivity | Device dimensions (cross-section area) | Device Geometry type (+ methods employed) | Ref. |
|---|---|---|---|---|---|
| 1. | PVDF/MXene (High voltage Electrospinning + micro-pillars) | 0.059 V $kPa^{-1}$ (piezoelectric) | 1 cm × 1 cm | Sandwiched (Electrospun mats + micro-structured PDMS moulds + long duration hot-pressing) | 12 |
| 2. | PDMS micro-cones | 0.098 $kPa^{-1}$ (capacitive) | 10 cm × 10 cm | Sandwiched (Micro-cone structured + moulding + laser cutting) | 22 |
| 3. | PDMS microstructure OFET | 0.55 $kPa^{-1}$ (capacitive) | 0.8 cm × 0.8 cm | Sandwiched (micro-pyramid structures + moulding) | 64 |
| 4. | Graphene-paper | 17.2 $kPa^{-1}$ (resistive) | NA | Sandwiched (stacked reduced graphene-oxide soaked papers) | 65 |
| 5. | ACNT/G/PDMS | 19.8 $kPa^{-1}$ (resistive) | 1.5 cm × 1.5 cm | Sandwiched (Microstructured PDMS + moulding + Carbon Nanotube/Graphene film) | 66 |
| 6. | CNTs/PDMS interlocked micro-dome | 15.1 $kPa^{-1}$ (resistive) | 1 cm × 1.5 cm | Sandwiched (CNT/PDMS micro-domes + moulding) | 67 |
| 7. | PDMS | 0.18 $kPa^{-1}$ (capacitive) | 1 cm × 1 cm | Sandwiched (cured porous PDMS + moulding + Aluminium fabric) | 68 |
| 8. | Ag nanowire/TPU | 7.24 $kPa^{-1}$ (capacitive) | NA | Sandwiched (Electrospinning + screen printing + ultrasonic bonding) | 69 |
| 9. | PVDF/ZnO nanofibers (High voltage Electrospinning) | 0.33 V $kPa^{-1}$ (piezoelectric) | NA | Sandwiched (Electrospinning + spray electrodes) | 70 |
| 10. | PVDF (Poled) film | 0.18 V $kPa^{-1}$ (piezoelectric) | 7 cm × 7 cm | Sandwiched (3D textile + poled PVDF film + coated electrode) | 71 |
| 11. | PVDF and PVDF+1wt% Ag (spin-coated) | 93 $kPa^{-1}$ (capacitive)<br>29 $kPa^{-1}$ (resistive)<br>~ 0.053 V $kPa^{-1}$ (piezoelectric) | ~ 3 cm × 3 cm (specific values in manuscript Table 1) | Sandwiched (flexible PET substrate + spin-coated PVDF / PVDF-Ag composite films) | **This study** |

# 4. Conclusions

In this study, we present a simple, scalable, and cost-effective spin coating route to fabricate multifunctional, flexible pressure sensors based on pristine PVDF and Ag incorporated PVDF composite films. The devices integrate capacitive, resistive, piezoelectric functionalities on a single flexible platform, enabling highly sensitive pressure and force sensing alongside self-powered energy harvesting. They exhibit a broad operational range, detecting ultra-low forces down to ~ $5 \times 10^{-4}$ N and withstanding pressures up to ~1.03 MPa. The incorporation of Ag particles enhances low-force resistive sensing and piezoelectric energy output. Structural characterization confirms the predominance of electroactive $\beta$ and $\gamma$ phases, which elucidates the efficient electromechanical conversion. The improved performance upon Ag-incorporation is attributed to $\beta$ phase stabilization, strengthened dipole polarization, more efficient interfacial charge transport, and localized MWS polarization. An optimized device could deliver output voltages up to ~ 8 $V_{PP}$ and short-circuit current of ~ 22 µA under periodic mechanical excitation, could successfully charge commercial capacitors, and power 7-segment LCD panels with gentle finger taps. Overall, the demonstrated flexibility, multifunctionality, wide sensing range, and self-powered operation of the PVDF/Ag composite sensors position them as strong candidates for next-generation wearable electronics, smart sensing platforms, human motion monitoring, and portable mechanical energy harvesting.

# Supporting Information

Supporting Information is available with the manuscript.

# Acknowledgment

This work was supported by the Defence Research and Development Organization, India, under Grant DFTM/03/3203/P/01/JATC-P2QP-01, awarded to A.S. The authors acknowledge the Nanoscale Research Facility (NRF) and the Central Research Facility (CRF) at IIT Delhi for characterization facilities. K.J.B acknowledges the Department of Science and Technology, India, for the INSPIRE PhD fellowship *vide* grant no. IF200526.

# Declaration of Competing Interests

The authors have no competing interests to declare.

# References

1. Z. Wang et al., “Flexible piezoelectric sensor with a sandwich structure composed of ionic conductive hydrogel and PVDF film,” IEEE Sensors J., vol. 24, no. 13, pp. 21339–21346, Jul. 2024, DOI: 10.1109/JSEN.2024.3402826.
2. X. Zhu et al., “Electrohydrodynamics-printed silver nanoparticle flexible pressure sensors with improved gauge factor,” IEEE Sensors J., vol. 21, no. 5, pp. 5836–5844, Mar. 2021, DOI: 10.1109/JSEN.2020.3038086.
3. G. Wang et al., “Flexible pressure sensor based on PVDF nanofiber,” Sens. Actuators A: Phys., vol. 280, pp. 319–325, Sep. 2018, DOI: 10.1016/j.sna.2018.07.057.
4. G. Walker, “A review of technologies for sensing contact location on the surface of a display,” J. Soc. Info. Display, vol. 20, no. 8, pp. 413–440, Aug. 2012, DOI: 10.1002/jsid.100.
5. R. S. Dahiya et al., “Tactile sensing—from humans to humanoids,” IEEE Trans. Robot., vol. 26, no. 1, pp. 1–20, Feb. 2010, DOI: 10.1109/TRO.2009.2033627.
6. J. J. Boland, “Within touch of artificial skin,” Nat. Mater., vol. 9, no. 10, pp. 790–792, Oct. 2010, DOI: 10.1038/nmat2861.

7. S. Patel et al., “A review of wearable sensors and systems with application in rehabilitation,” J. NeuroEng. Rehabil., vol. 9, no. 21, pp. 1–17, Dec. 2012, DOI: 10.1186/1743-0003-9-21.
8. X. Hu et al., “Multiscale disordered porous fibers for self-sensing and self-cooling integrated smart sportswear,” ACS Nano, vol. 14, no. 1, pp. 559–567, Jan. 2020, DOI: 10.1021/acsnano.9b06899.
9. Y. Lu et al., “Highly sensitive wearable 3D piezoresistive pressure sensors based on graphene coated isotropic non-woven substrate,” Compos. - A: Appl. Sci. Manuf., vol. 117, pp. 202–210, Feb. 2019, DOI: 10.1016/j.compositesa.2018.11.023.
10. G. R. Kirikera et al., “Mimicking the biological neural system using electronic logic circuits,” in Proc. SPIE 5384, Smart Structures and Materials 2004: Smart Sensor Technology and Measurement Systems, San Diego, CA, USA, 2004, pp. 148-157, DOI: 10.1117/12.540174.
11. D. Ryu et al., “In situ reduction of gold nanoparticles in PDMS matrices and applications for large strain sensing,” Smart Struct. Syst., vol. 8, no. 5, pp. 471–486, Nov. 2011, DOI: 10.12989/SSS.2011.8.5.471.
12. X. Wang et al., “A flexible piezoelectric PVDF/MXene pressure sensor for roughness discrimination,” IEEE Sensors J., vol. 24, no. 5, pp. 7176–7184, Mar. 2024, DOI: 10.1109/JSEN.2024.3352284.
13. M. Berggren et al., “Organic materials for printed electronics,” Nat. Mater., vol. 6, no. 1, pp. 3–5, Jan. 2007, DOI: 10.1038/nmat1817.
14. J. Perelaer et al., “Printed electronics: the challenges involved in printing devices, interconnects, and contacts based on inorganic materials,” J. Mater. Chem., vol. 20, no. 39, pp. 8446-8453, Jun. 2010, DOI: 10.1039/c0jm00264j.
15. T. Sekitani et al., “Stretchable, large-area organic electronics,” Adv. Mater., vol. 22, no. 20, pp. 2228–2246, May 2010, DOI: 10.1002/adma.200904054.
16. E. T. Thostenson et al., “Carbon nanotube networks: sensing of distributed strain and damage for life prediction and self healing,” Adv. Mater., vol. 18, no. 21, pp. 2837–2841, Nov. 2006, DOI: 10.1002/adma.200600977.
17. M. Wang et al., “Enhanced electrical conductivity and piezoresistive sensing in multi-wall carbon nanotubes/polydimethylsiloxane nanocomposites *via* the construction of a self-segregated structure,” Nanoscale, vol. 9, no. 31, pp. 11017–11026, May 2017, DOI: 10.1039/C7NR02322G.

18. D. J. Lipomi et al., “Skin-like pressure and strain sensors based on transparent elastic films of carbon nanotubes,” Nat. Nanotechnol., vol. 6, no. 12, pp. 788–792, Dec. 2011, DOI: 10.1038/nnano.2011.184.
19. Z. Li et al., “Multidimensional hierarchical fabric-based supercapacitor with bionic fiber microarrays for smart wearable electronic textiles,” ACS Appl. Mater. Interfaces, vol. 11, no. 49, pp. 46278–46285, Dec. 2019, DOI: 10.1021/acsami.9b19078.
20. F. Sun et al., “Stretchable conductive fibers of ultrahigh tensile strain and stable conductance enabled by a worm-shaped graphene microlayer,” Nano Lett., vol. 19, no. 9, pp. 6592–6599, Sep. 2019, DOI: 10.1021/acs.nanolett.9b02862.
21. H. Xue et al., “A wearable pyroelectric nanogenerator and self-powered breathing sensor,” Nano Energy, vol. 38, pp. 147–154, Aug. 2017, DOI: 10.1016/j.nanoen.2017.05.056.
22. Y. Qin et al., “Dual-mode flexible capacitive sensor for proximity-tactile interface and wireless perception,” IEEE Sensors J., vol. 22, no. 11, pp. 10446–10453, Jun. 2022, DOI: 10.1109/JSEN.2022.3171218.
23. Y. Wang et al., “Machine learning-enhanced flexible mechanical sensing,” Nano-Micro Lett., vol. 15, no. 55, pp. 1-33, Dec. 2023, DOI: 10.1007/s40820-023-01013-9.
24. S. Patranabish et al., “Designer peptide-PVDF composite films for high-performance energy harvesting,” Macromol. Rapid Commun., vol. 43, no. 23, pp. 2200493 (1-13), Dec. 2022, DOI: 10.1002/marc.202200493.
25. B. Li et al., “Sensitivity of pressure sensors enhanced by doping silver nanowires,” Sensors, vol. 14, no. 6, pp. 9889–9899, Jun. 2014, DOI: 10.3390/s140609889.
26. Md. J. Islam et al., “Piezoelectric nanogenerators fabricated using spin coating of poly(vinylidene fluoride) and ZnO composite,” Nanomaterials, vol. 13, no. 7, pp. 1289 (1-15), Apr. 2023, DOI: 10.3390/nano13071289.
27. Y. Yu et al., “Modification of polyvinylidene fluoride membrane by silver nanoparticles-graphene oxide hybrid nanosheet for effective membrane biofouling mitigation,” Chemosphere, vol. 268, pp. 129187 (1-9), Apr. 2021, DOI: 10.1016/j.chemosphere.2020.129187.
28. S. Devinder et al., “Low-cost, interdigitated capacitive sensor using laser-written graphene foam for touch, proximity, and liquid level detection,” Appl. Phys. Lett., vol. 123, no. 16, pp. 164101 (1-6), Oct. 2023, DOI: 10.1063/5.0178446.

29. A. K. Yagati et al., “Laser-induced graphene interdigitated electrodes for label-free or nanolabel-enhanced highly sensitive capacitive aptamer-based biosensors,” Biosens. Bioelectron., vol. 164, pp. 112272 (1-10), Sep. 2020, DOI: 10.1016/j.bios.2020.112272.
30. A. F. Carvalho et al., “Laser-induced graphene strain sensors produced by ultraviolet irradiation of polyimide,” Adv. Funct. Mater., vol. 28, no. 52, pp. 1805271 (1-8), Dec. 2018, DOI: 10.1002/adfm.201805271.
31. A. J. Cheng et al., “Recent advances of capacitive sensors: materials, microstructure designs, applications, and opportunities,” Adv. Mater. Technol., vol. 8, no. 11, pp. 2201959 (1-34), Apr. 2023, DOI: 10.1002/admt.202201959.
32. A. Chortos et al., “Pursuing prosthetic electronic skin,” Nat. Mater., vol. 15, no. 9, pp. 937–950, Jul. 2016, DOI: 10.1038/nmat4671.
33. K. Kim et al., “Static force measurement using piezoelectric sensors,” J. Sens., vol. 2021, no. 1, pp. 1-8, Jan. 2021, DOI: 10.1155/2021/6664200.
34. M. Amjadi et al., “Stretchable, skin-mountable, and wearable strain sensors and their potential applications: a review,” Adv. Funct. Mater., vol. 26, no.11, pp.1678–1698, Feb. 2016, DOI: 10.1002/adfm.201504755.
35. X. Cao et al., “Piezoelectric nanogenerators derived self-powered sensors for multifunctional applications and artificial intelligence,” Adv. Funct. Mater., vol. 31, no. 33, pp. 2102983 (1-31), Jun. 2021, DOI: 10.1002/adfm.202102983.
36. Q. He et al., “Quantitative characterization of the anisotropy of the stress-optical properties of polyethylene terephthalate films based on the photoelastic method,” Polymers, vol. 14, no. 16, pp. 3257 (1-14), Aug. 2022, DOI: 10.3390/polym14163257.
37. P. Martins et al., “Electroactive phases of poly(vinylidene fluoride): Determination, processing and applications,” Prog. in Polym. Sci., vol. 39, no. 4, pp. 683–706, Apr. 2014, DOI: 10.1016/j.progpolymsci.2013.07.006.
38. N. A. Hoque et al., “Biowaste crab shell-extracted chitin nanofiber-based superior piezoelectric nanogenerator,” J. Mater. Chem. A, vol. 6, no. 28, pp. 13848–13858, Jun. 2018, DOI: 10.1039/C8TA04074E.
39. N. A. Hoque et al., “Er3+ /Fe3+ stimulated electroactive, visible light emitting, and high dielectric flexible PVDF film based piezoelectric nanogenerators: a simple and superior self-powered energy harvester with remarkable power density,” ACS Appl. Mater. Interfaces, vol. 9, no. 27, pp. 23048–23059, Jul. 2017, DOI: 10.1021/acsami.7b08008.

40. M. Keskar et al., “Synthesis and characterization of silver nanoparticle-loaded amorphous calcium phosphate microspheres for dental applications,” Nanoscale Adv., vol. 1, no. 2, pp. 627–635, Oct. 2019, DOI: 10.1039/C8NA00281A.
41. M. Goudarzi et al., “Biosynthesis and characterization of silver nanoparticles prepared from two novel natural precursors by facile thermal decomposition methods,” Sci. Rep., vol. 6, no. 1, pp. 32539 (1-13), Sep. 2016, DOI: 10.1038/srep32539.
42. D. C. Bassett, “Polymer spherulites: a modern assessment,” J. Macromol. Sci. - Phys., vol. 42, no. 2, pp. 227–256, Jan. 2003, DOI: 10.1081/MB-120017116.
43. P. Thakur et al., “The role of cerium( iii )/yttrium( iii ) nitrate hexahydrate salts on electroactive β phase nucleation and dielectric properties of poly(vinylidene fluoride) thin films,” RSC Adv., vol. 5, no. 36, pp. 28487–28496, Mar. 2015, DOI: 10.1039/C5RA03524D.
44. J.-H. Li et al., “The double effects of silver nanoparticles on the PVDF membrane: surface hydrophilicity and antifouling performance,” Appl. Surf. Sci., vol. 265, pp. 663–670, Jan. 2013, DOI: 10.1016/j.apsusc.2012.11.072.
45. K. Polat, “Energy harvesting from a thin polymeric film based on PVDF-HFP and PMMA blend,” Appl. Phys. A, vol. 126, no. 7, pp. 497 (1-8), Jul. 2020, DOI: 10.1007/s00339-020-03698-w.
46. B. Charlot et al., “PVDF/PMMA blend pyroelectric thin films,” J. Mater. Sci.: Mater. Electron., vol. 22, no. 12, pp. 1766–1771, Dec. 2011, DOI: 10.1007/s10854-011-0360-7.
47. S. Apelt et al., “Poly(vinylidene fluoride-co-trifluoroethylene) thin films after dip- and spin-coating,” Macromol. Mater. Eng., vol. 307, no. 10, pp. 2200296 (1-8), Oct. 2022, DOI: 10.1002/mame.202200296.
48. R. Qin et al., “A new strategy for the fabrication of a flexible and highly sensitive capacitive pressure sensor,” Microsyst. Nanoeng., vol. 7, no. 1, pp. 100 (1-12), Nov. 2021, DOI: 10.1038/s41378-021-00327-1.
49. S. Masihi et al., “Highly sensitive porous PDMS-based capacitive pressure sensors fabricated on fabric platform for wearable applications,” ACS Sens., vol. 6, no. 3, pp. 938–949, Mar. 2021, DOI: 10.1021/acssensors.0c02122.

50. C. Lv et al., “Ultrasensitive linear capacitive pressure sensor with wrinkled microstructures for tactile perception,” Adv. Sci., vol. 10, no. 14, pp. 2206807 (1-10), May 2023, DOI: 10.1002/advs.202206807.
51. S. Wu et al., “Preparation and characterization of highly conductive pvdf/pan conjugate electrospun fibrous membranes with embedded silver nanoparticles,” Polymers, vol. 16, no. 24, pp. 3540 (1-19), Dec. 2024, DOI: 10.3390/polym16243540.
52. J. S. Sefadi et al., “Graphene-metal oxide nanoparticles on piezoelectric and pyroelectric effect of polyvinylidene fluoride (PVDF),” in Handbook of Polymer and Ceramic Nanotechnology, C. M. Hussain and S. Thomas, Eds., Cham: Springer International Publishing, Aug. 2021, pp. 1–24. DOI: 10.1007/978-3-030-10614-0_34-1.
53. Q. Shu et al., “Flexible resistive tactile pressure sensors,” J. Mater. Chem. A, vol. 12, no. 16, pp. 9296-9321, Mar. 2024, DOI: 10.1039/D3TA06976A.
54. S. Baskaran et al., “Strain gradient induced electric polarization in $\alpha$ -phase polyvinylidene fluoride films under bending conditions,” J. Appl. Phys., vol. 111, no. 1, pp. 014109 (1-5), Jan. 2012, DOI: 10.1063/1.3673817.
55. F. Xu et al., “Recent developments for flexible pressure sensors: a review,” Micromachines, vol. 9, no. 11, pp. 580 (1-17), Nov. 2018, DOI: 10.3390/mi9110580.
56. W. Yang et al., “Recent advances in the development of flexible sensors: mechanisms, materials, performance optimization, and applications,” J. Electron. Mater., vol. 51, no. 12, pp. 6735–6769, Dec. 2022, DOI: 10.1007/s11664-022-09922-y.
57. D. Mandal et al., “Preparation of silver nanoparticles doped PVDF: formation of piezoelectric polymorph”, 18th International Conference On Composite Materials, Jeju Island, Korea, pp. 1-4, Aug. 21-26, 2011, DOI: 10.48550/arXiv.1109.0682.
58. A. Issa et al., “Physico-mechanical, dielectric, and piezoelectric properties of PVDF electrospun mats containing silver nanoparticles,” C, vol. 3, no. 4, pp. 30 (1-16), Oct. 2017, DOI: 10.3390/c3040030.
59. M. P. Kim et al., “High-performance triboelectric devices *via* dielectric polarization: a review,” Nanoscale Res. Lett., vol. 16, no. 1, pp. 35 (1-14), Dec. 2021, DOI: 10.1186/s11671-021-03492-4.

60. X. Shen et al., “Preparation and dielectric properties of multilayer Ag@FeNi-MOF/PVDF composites,” J. Mater. Sci: Mater. Electron., vol. 33, no. 8, pp. 5311–5324, Mar. 2022, DOI: 10.1007/s10854-022-07722-y.
61. Y. Wang et al., “Progress in piezoelectric nanogenerators based on PVDF composite films,” Micromachines, vol. 12, no. 11, pp. 1278 (1-18), Oct. 2021, DOI: 10.3390/mi12111278.
62. X. Fan et al., “PEDOT:PSS materials for optoelectronics, thermoelectrics, and flexible and stretchable electronics,” J. Mater. Chem. A, vol. 11, no. 35, pp. 18561–18591, Aug. 2023, DOI: 10.1039/D3TA03213B.
63. C. Wu et al., “Triboelectric nanogenerator: a foundation of the energy for the new era,” Adv. Energy Mater., vol. 9, no. 1, pp. 1802906 (1-25), Jan. 2019, DOI: 10.1002/aenm.201802906.
64. S. C. B. Mannsfeld *et al.*, “Highly sensitive flexible pressure sensors with microstructured rubber dielectric layers”, Nat. Mater., vol. 9, no. 10, pp. 859–864, Sep. 2010, DOI: 10.1038/nmat2834.
65. L. Q. Tao *et al.*, “Graphene-paper pressure sensor for detecting human motions”, ACS Nano, vol. 11, no. 9, pp. 8790–8795, Aug. 2017, DOI: 10.1021/acsnano.7b02826.
66. M. Jian *et al.*, “Flexible and highly sensitive pressure sensors based on bionic hierarchical structures”, Adv. Funct. Mater., vol. 27, no. 9, Jan. 2017, DOI: 10.1002/adfm.201606066.
67. J. Park *et al.*, “Giant tunneling piezoresistance of composite elastomers with interlocked microdome arrays for ultrasensitive and multimodal electronic skins”, ACS Nano, vol. 8, no. 5, pp. 4689–4697, Mar. 2014, DOI: 10.1021/nn500441k.
68. J. Hwang *et al.*, “Fabrication of hierarchically porous structured PDMS composites and their application as a flexible capacitive pressure sensor”, Composites Part B: Engineering, vol. 211, p. 108607, Apr. 2021, DOI: 10.1016/j.compositesb.2021.108607.
69. J. Wang et al., “Highly sensitive, breathable, and flexible pressure sensor based on electrospun membrane with assistance of AgNW/TPU as composite dielectric layer”, Sensors, vol. 20, no. 9, p. 2459, Apr. 2020, DOI: 10.3390/s20092459.
70. W. Deng et al., “Cowpea-structured PVDF/ZnO nanofibers based flexible self-powered piezoelectric bending motion sensor towards remote control of gestures”, Nano Energy, vol. 55, pp. 516–525, Jan. 2019, doi: 10.1016/j.nanoen.2018.10.049.
71. S. Ahn et al., “Wearable multimode sensors with amplified piezoelectricity due to the multi local strain using 3D textile structure for detecting human body signals”, Nano Energy, vol. 74, p. 104932, Aug. 2020, DOI: 10.1016/j.nanoen.2020.104932.

---- *Supplementary Information* ----

# PVDF/Ag-based Flexible and Multifunctional Pressure Sensors with Dynamic Energy Harvesting Capability

Sourav Patranabish[1,a], Kaustav Jit Bora[1], and Aloka Sinha[1,*]

[1]Department of Physics, Indian Institute of Technology Delhi, Hauz Khas, New Delhi, Delhi 110016, India

[a]Current Address: Shaping Matter Lab, Faculty of Aerospace Engineering, Delft University of Technology, Kluyverweg 1, 2629 HS Delft, The Netherlands

*Corresponding Author Email: aloka@physics.iitd.ac.in*

# Table of contents

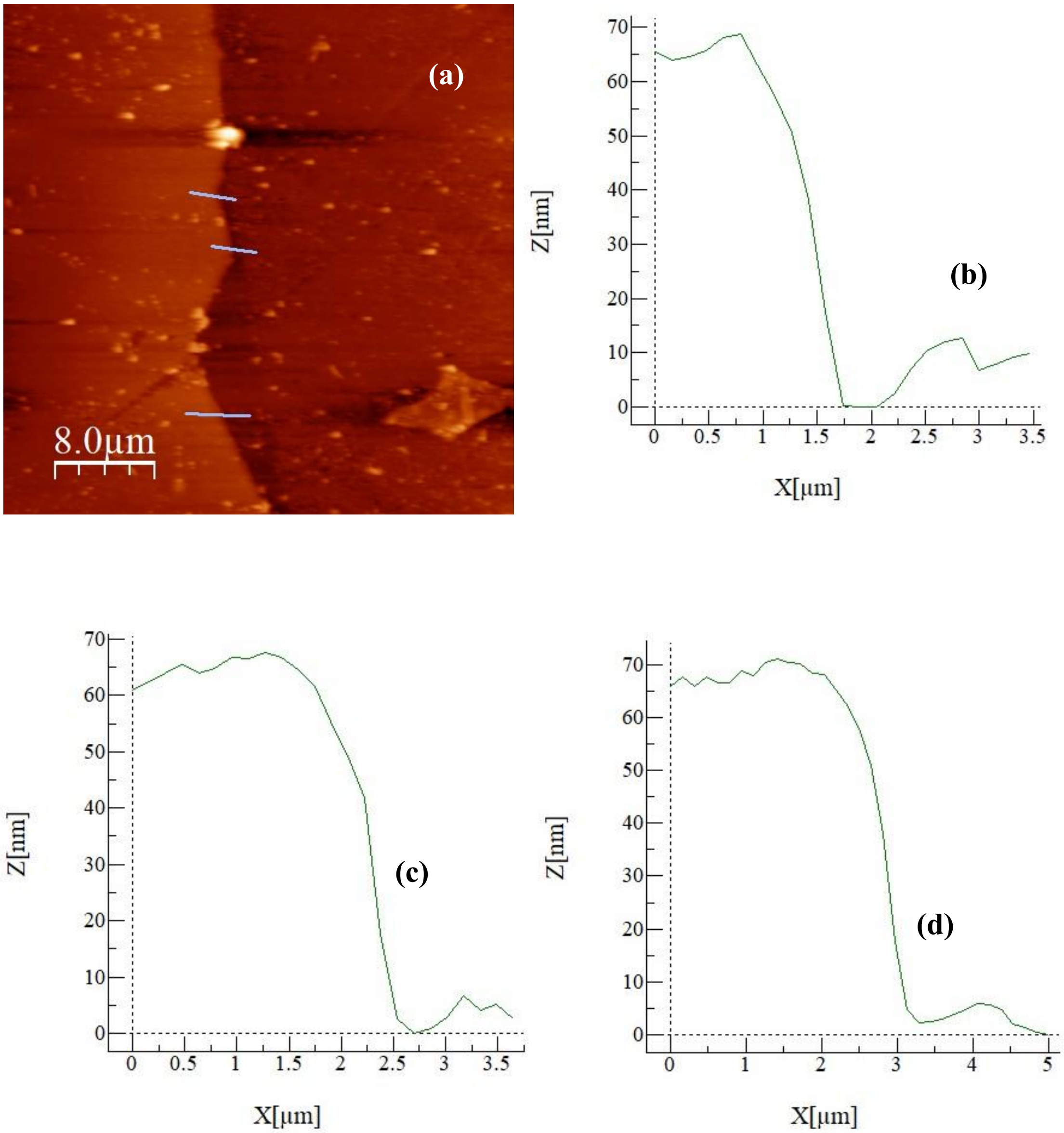

**Fig. S1**. The AFM image and height profile of ITO layer on PET substrate. The three height profiles (b-c) correspond to the three straight lines drawn on (a).

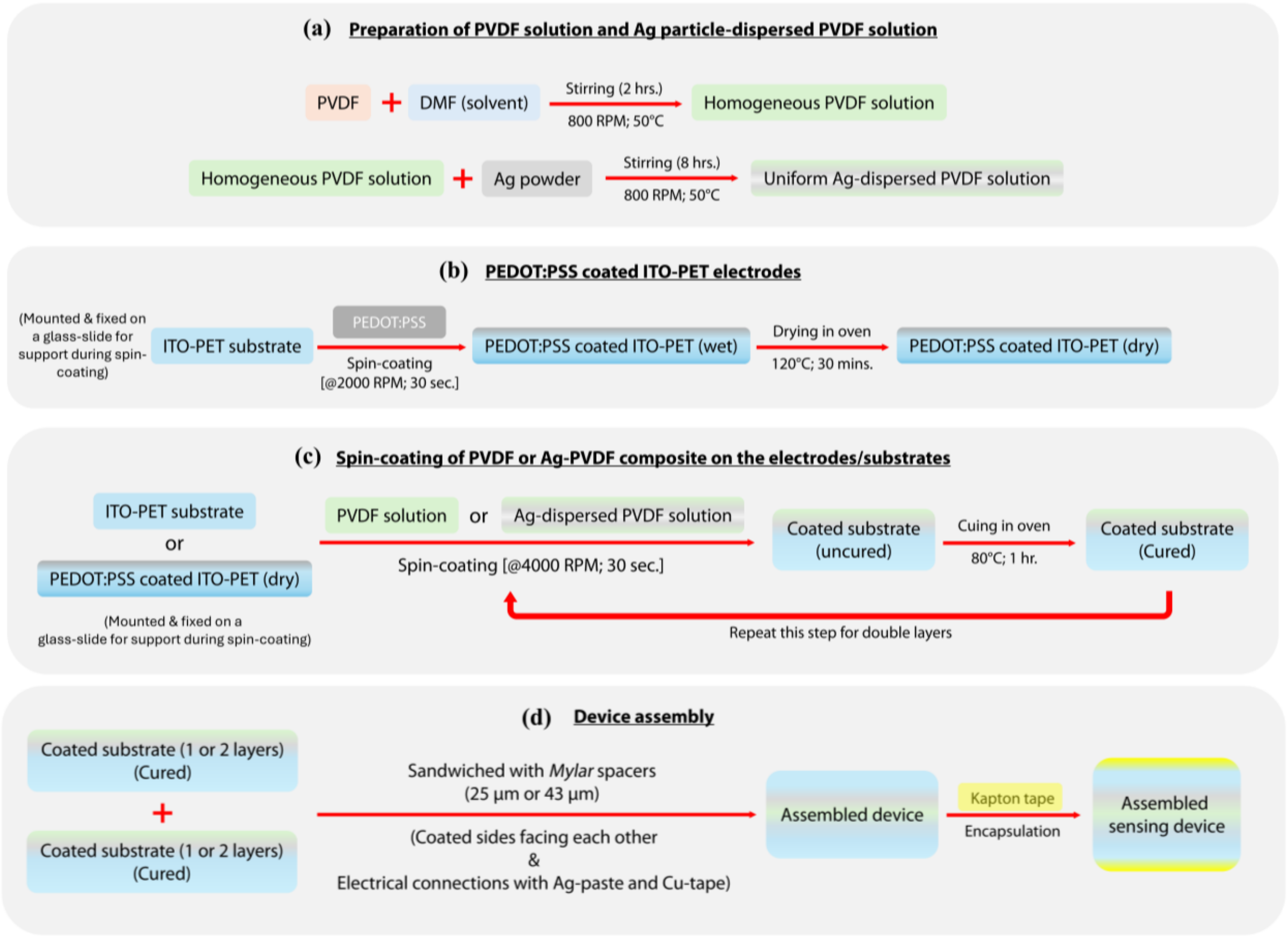

**Fig. S2**. A stepwise schematic of the fabrication steps: (a) preparation of PVDF solution and Ag particle-dispersed PVDF solution, (b) coating of PEDOT:PSS on the ITO-PET electrodes, (c) spin-coating of PVDF or Ag-PVDF composites on the electrodes/substrates, and (d) the assembly steps of the pressure sensing devices. For spin-coating, the flexible substrates were first mounted and fixed on a solid glass slide for support during the spin-coating process.

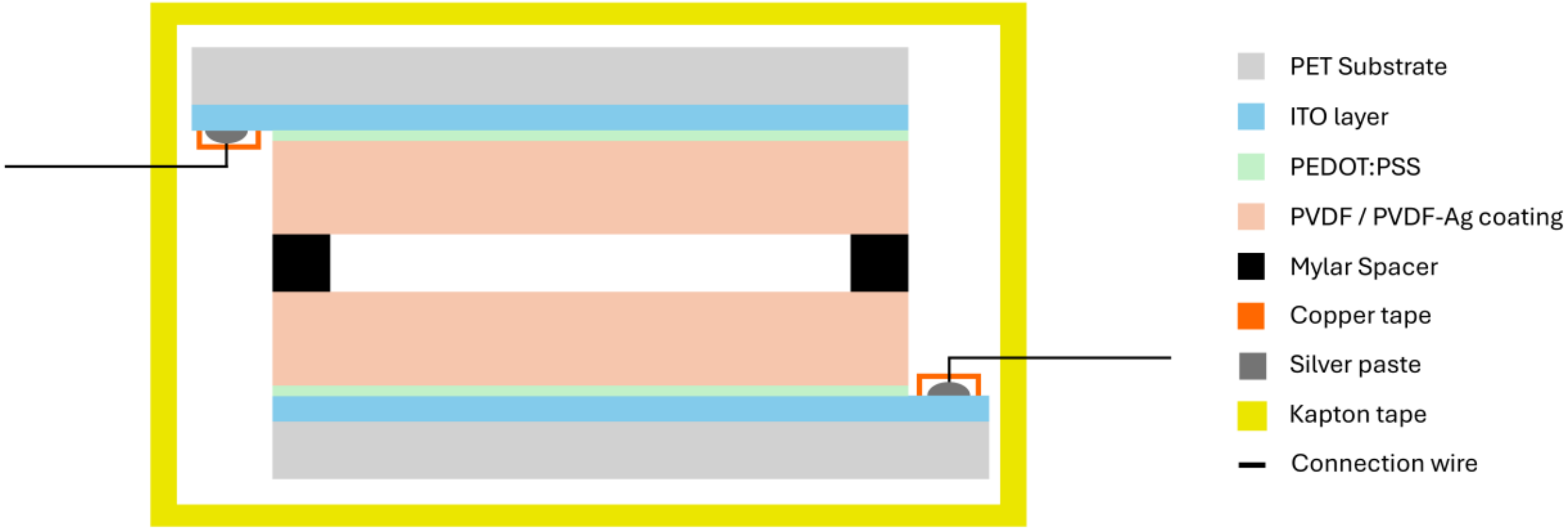

**Fig. S3**. Schematic vertical cross-sectional illustration of the fabricated flexible pressure sensor (FPS) device assembly. The different components are shown using the colour codes.

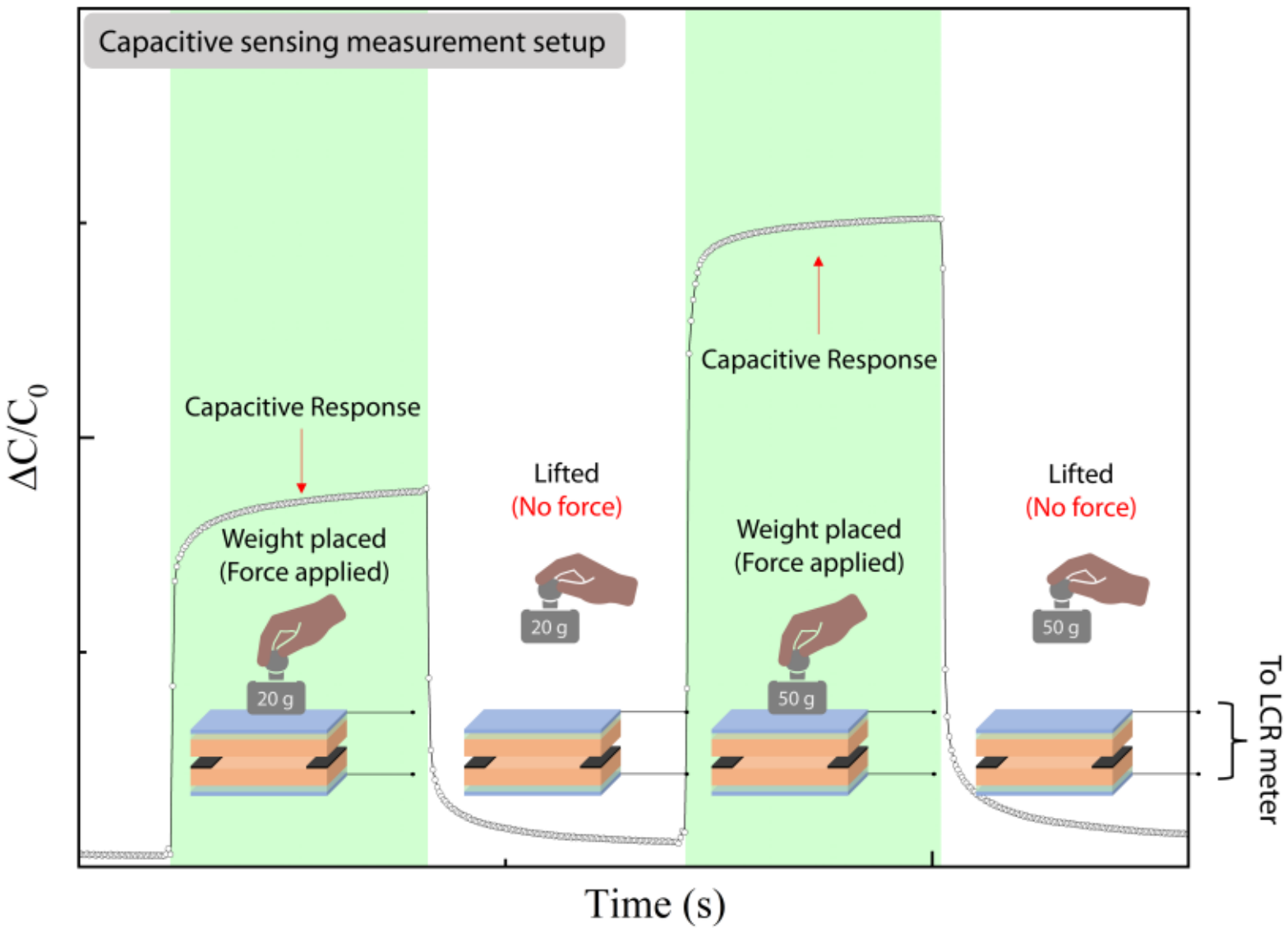

**Fig. S4**. A schematic of the capacitive sensing measurement setup and procedure. Capacitive response (representative - not to scale) is obtained when the weight is placed (force applied) on top of the device, and no response is obtained when the weight is lifted (no force).

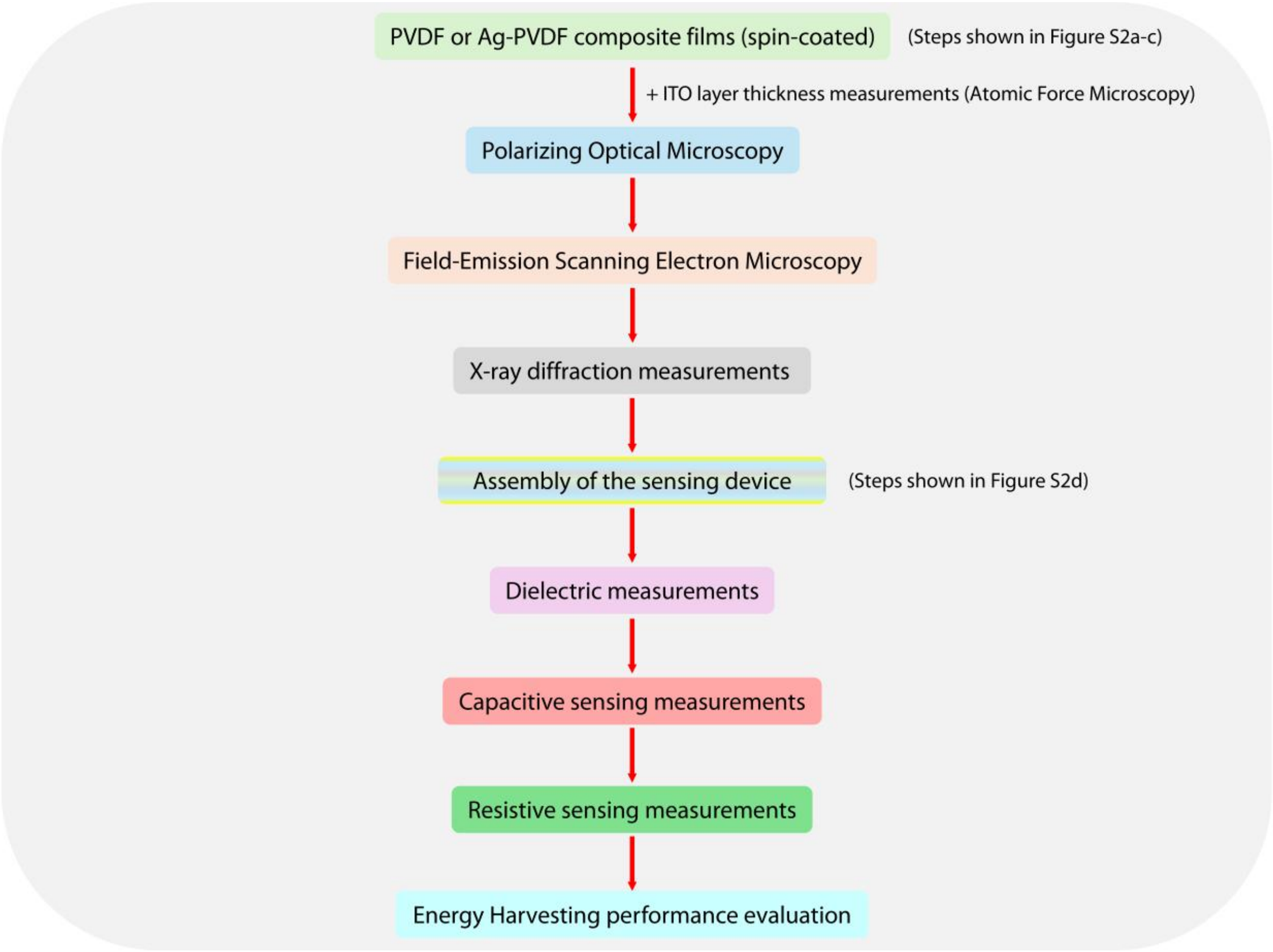

**Fig. S5**. Schematic flow-chart of the characterization processes related to the flexible pressure sensor (FPS) devices fabricated and studied in this work.

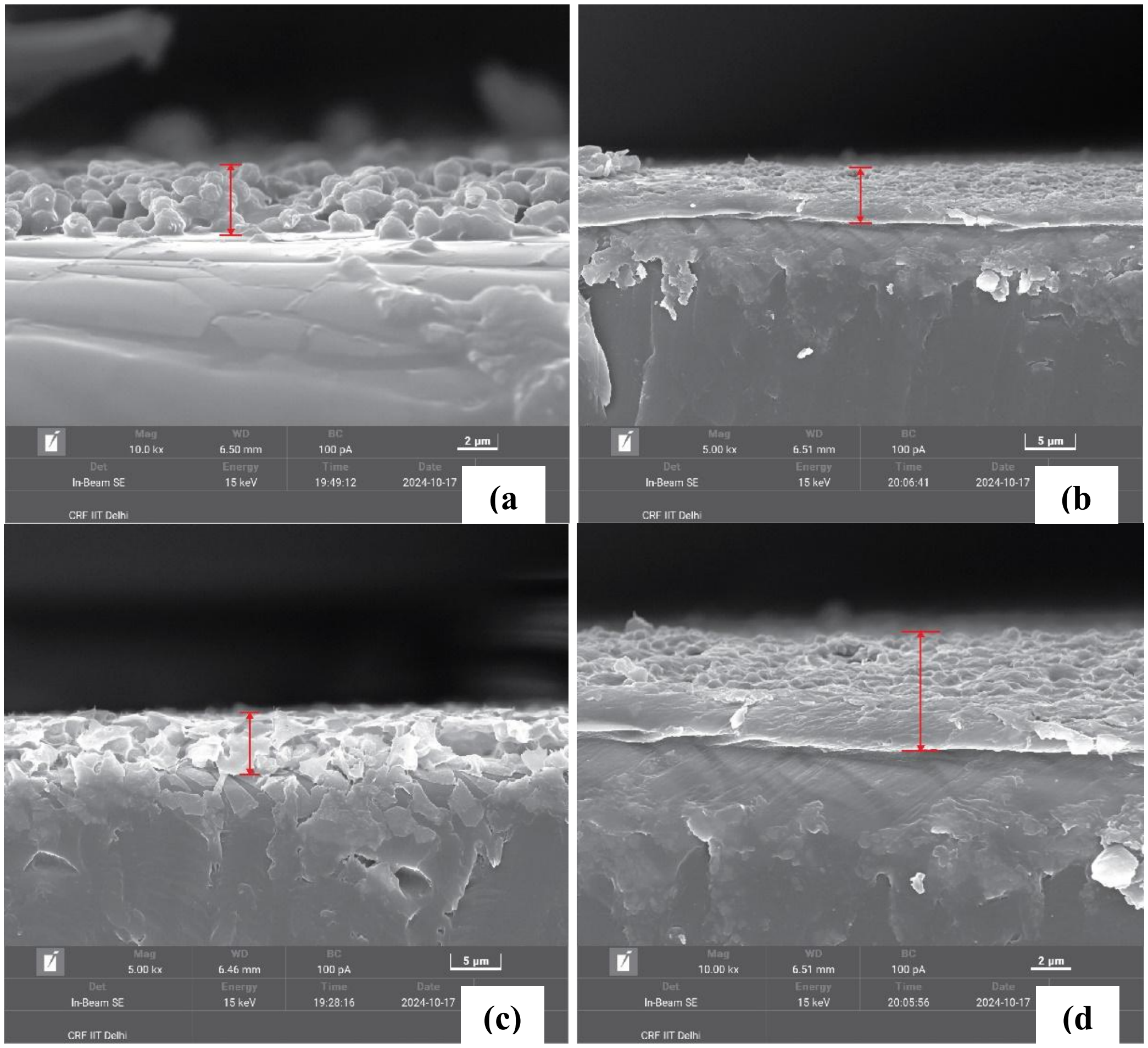

**Fig. S6**. The cross-section FESEM images of (a) single-layer PVDF, (b) double-layer PVDF, (c) single layer of PVDF+ 1wt% Ag, and (d) double layer of PVDF+ 1wt% Ag. The red arrows in each figure mark the coated region while the bottom part of the images represent the ITO-coated flexible PET substrate.

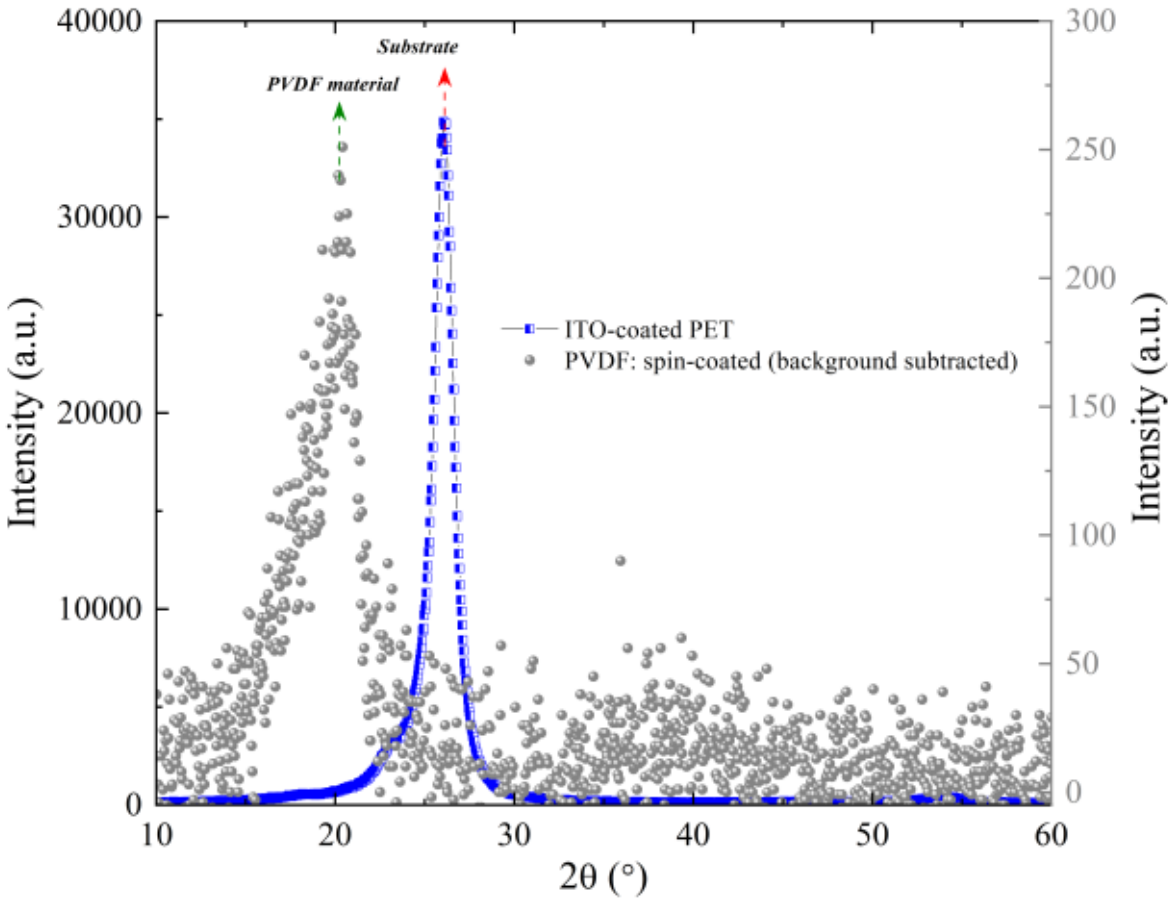

**Fig. S7**. The XRD-pattern of PET-substrate loaded with spin-coated PVDF film. The high intensity of PET substrate dominates – rendering the detection of PVDF film difficult. A background subtraction yields the intensity profile of PVDF film but with large scattering. Thus, the film was peeled-off the substrate before XRD measurements, for the data presented in this manuscript.

## S8. Deconvolution of XRD profiles of the films:

The XRD patterns of the PVDF and PVDF + 1 wt% Ag films, and their deconvoluted profiles are shown in Fig. S8. The most prominent and intense peak at $2\theta = 20.5°$ appears due to the contributions from two distinct peaks at 20.25° [(110)/(200)] and 20.8° [(110)/(200)], both of which correspond to the highly polar $\beta$-phase [R1-R7]. These are shown in purple and blue in Fig. S8. The deconvolution also reveals the presence of a peak at $2\theta = 18.5°$ [(020)/(202)] corresponding to the moderately polar $\gamma$-phase and its is shown in orange [R1, R8-R10]. The amorphous contributions to the background are shown in green. From these deconvoluted curves, we calculated the total degree of crystallinity ($\xi_{Ct}$), the degree of $\beta$-crystallinity ($\xi_{\beta}$), and $\gamma$-crystallinity ($\xi_{\gamma}$) using the following equations [R2, R8].

$$\xi_{Ct} = \frac{\sum A_{Cr}}{\sum A_{Cr} + \sum A_{amr}} \times 100\% \tag{1}$$

$$\xi_{\beta} = \xi_{Ct} \times \frac{\sum A_{\beta}}{\sum A_{\beta} + \sum A_{\gamma}} \ \% \tag{2}$$

$$\xi_{\gamma} = \xi_{Ct} \times \frac{\sum A_{\gamma}}{\sum A_{\beta} + \sum A_{\gamma}} \ \% \tag{3}$$

Where, $\sum A_{Cr}$ and $\sum A_{amr}$ are the summations of the corresponding integral areas of the crystalline peaks and the amorphous halo (green), respectively. The quantities $\sum A_{\beta}$, and $\sum A_{\gamma}$ indicate the total integral area from the $\beta$ and $\gamma$ crystalline peaks in Fig. S8, respectively. The crystallite percentage ($\xi_{\beta}$) of the highly polar $\beta$-phase increased from ~ 43.54% to ~ 52.86 % after the incorporation of Ag particles. Since piezoelectric response of PVDF-based composites is directly related to the $\beta$-crystallinity, it indicates the possibility of enhanced piezoelectric performance with the Ag-incorporated films [R2, R8].

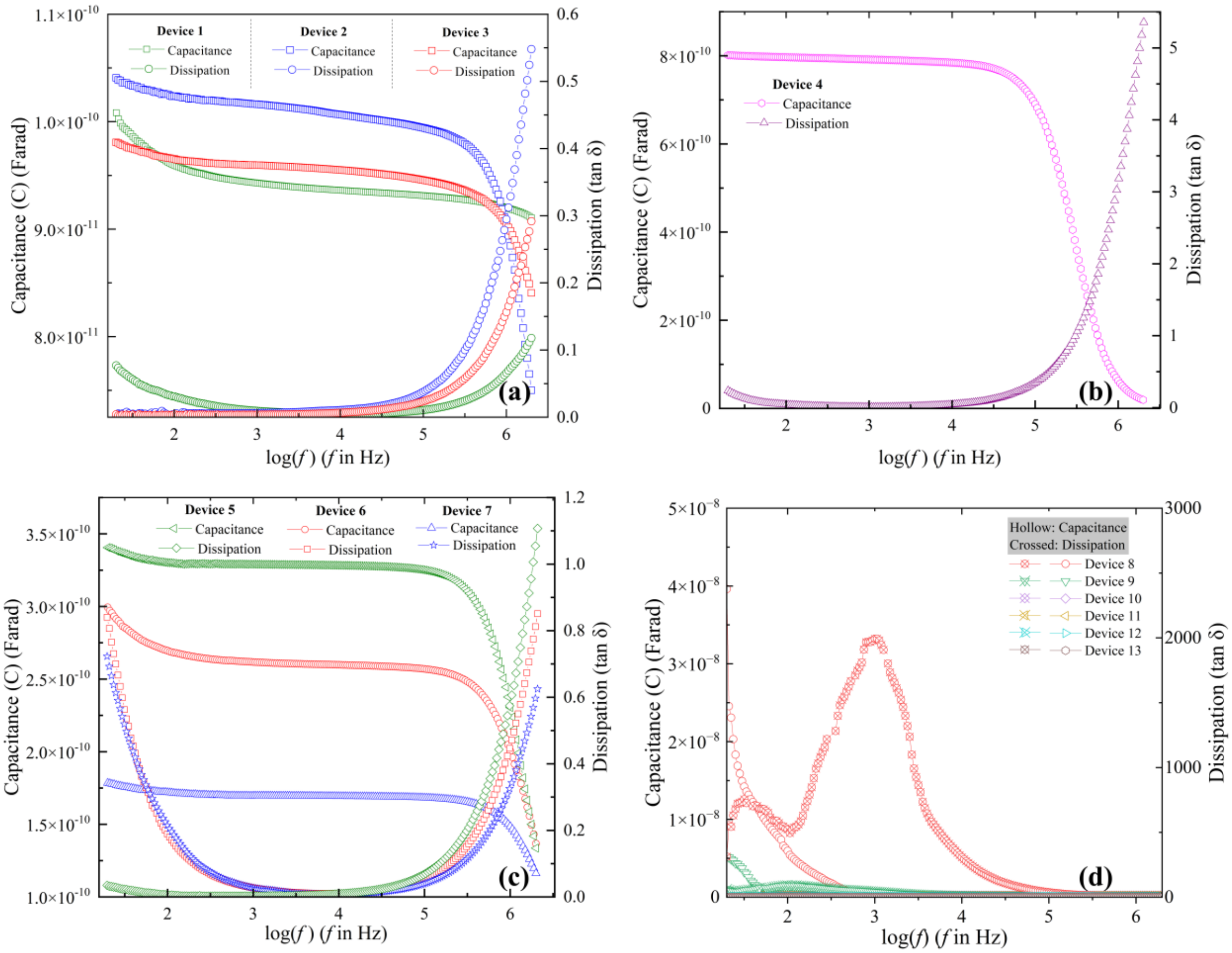

**Fig. S9**. Frequency dependent capacitance and dissipation factor (tan δ) of devices (a) 1 to 3, (b) 4, (c) 5 to 7 and (d) 8 to 13.

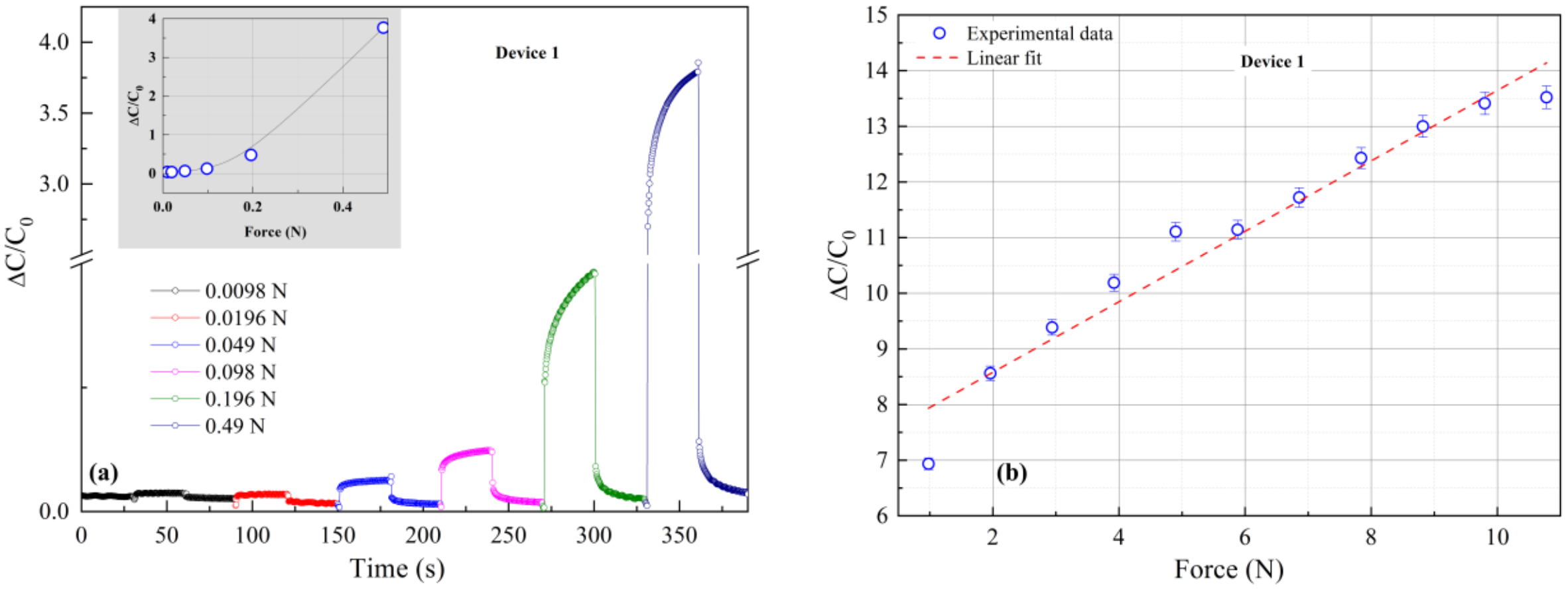

**Fig. S10**. Device 1: (a) $ΔC/C_0$ as a function of time for different applied forces up to ~ 0.49 N, and (b) $ΔC/C_0$ as a function of the applied forces.

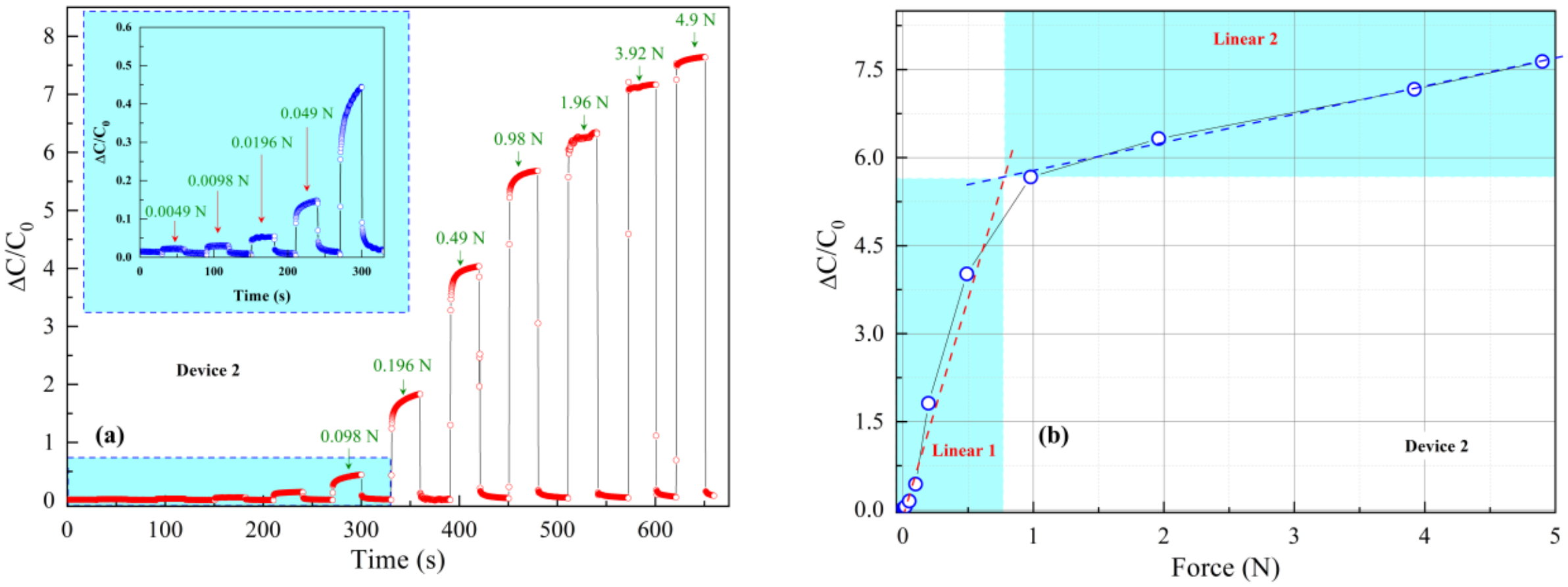

**Fig. S11**. Device 2: (a) $\Delta C/C_0$ as a function of time for different applied forces, and (b) $\Delta C/C_0$ as a function of the applied forces.

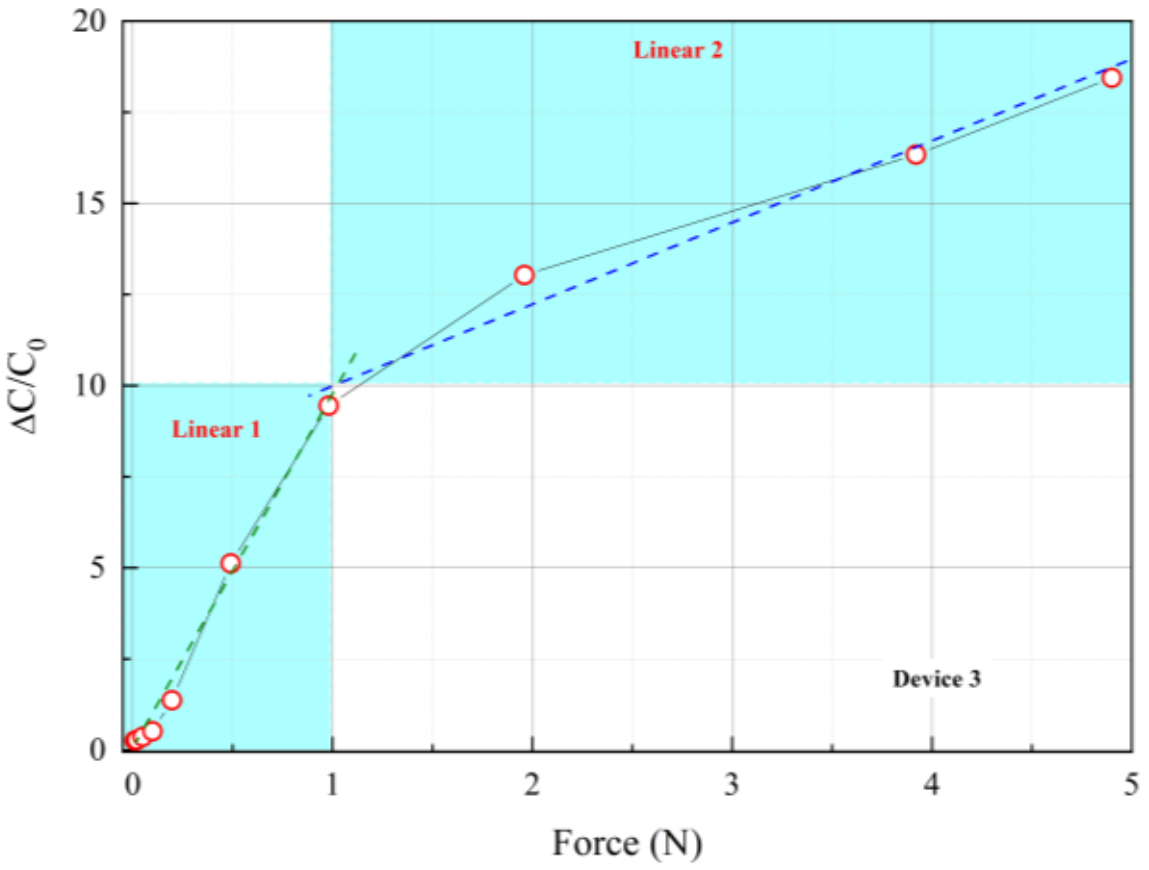

**Fig. S12**. Device 3: $\Delta C/C_0$ as a function of the applied forces.

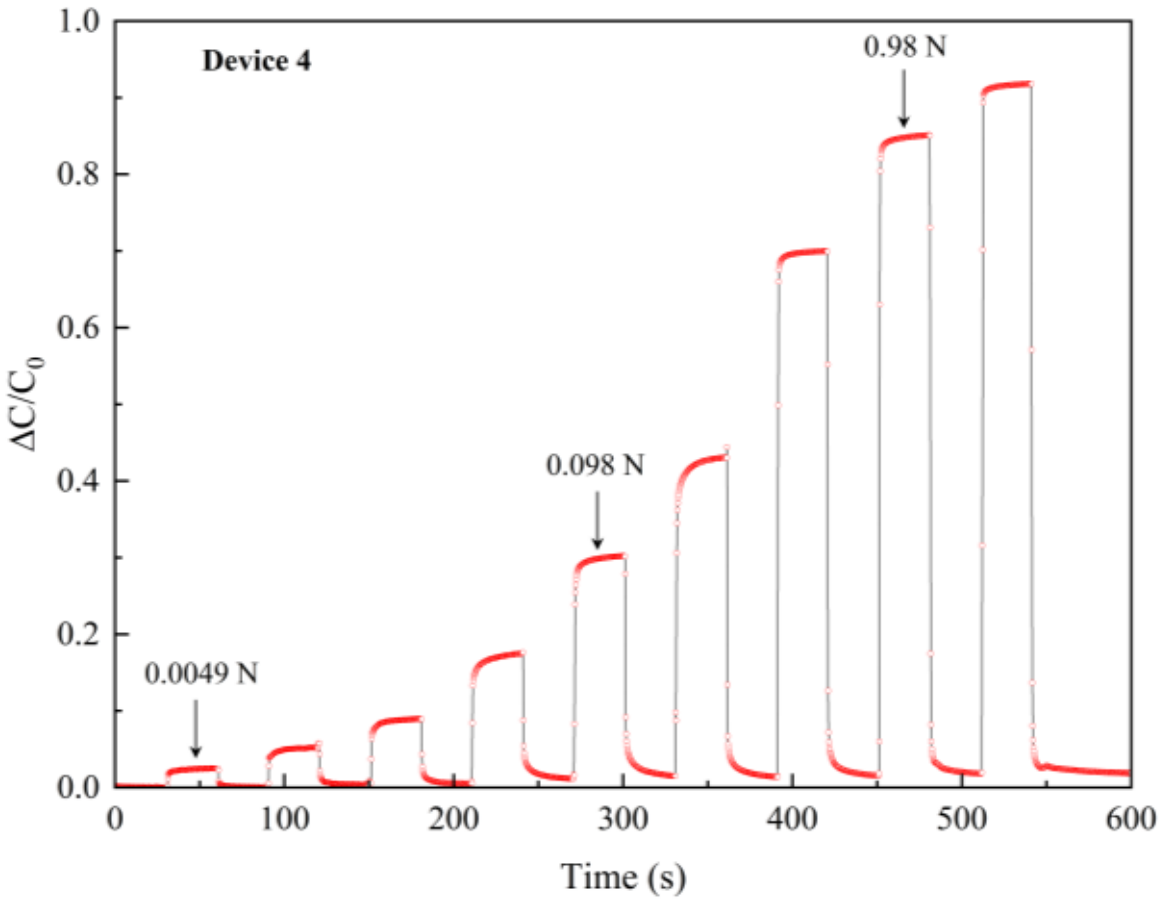

**Fig. S13**. Device 4: $\Delta C/C_0$ as a function of time for different applied forces.

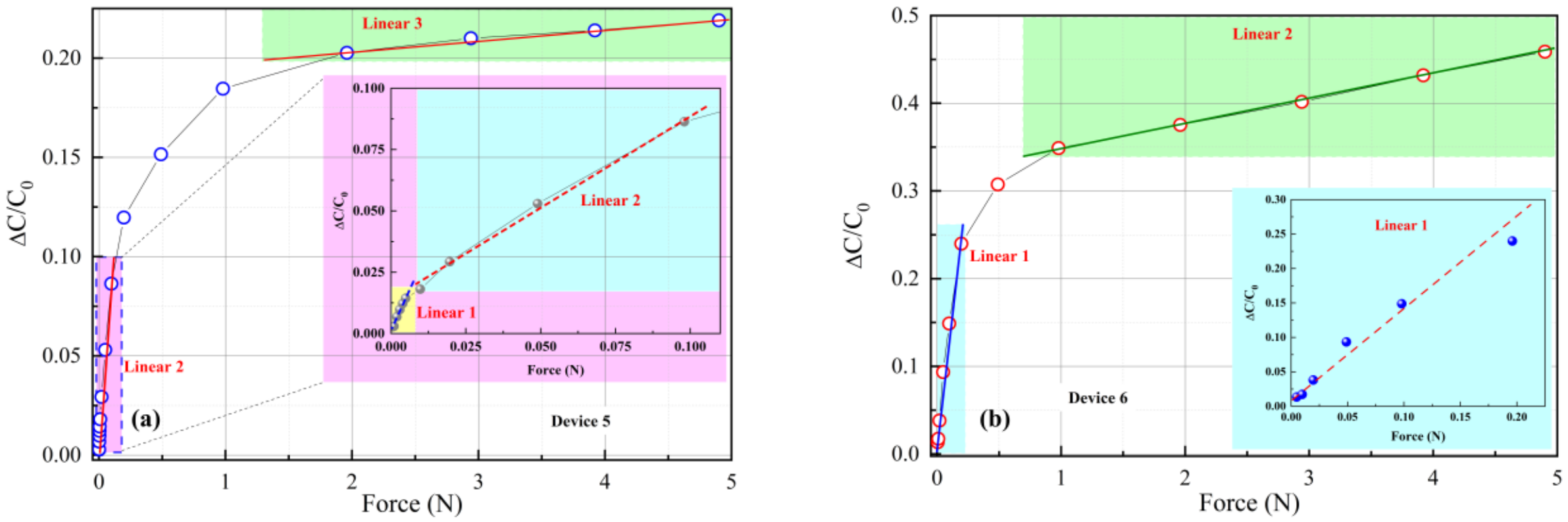

**Fig. S14**. $\Delta C/C_0$ as a function of the applied forces for (a) Device 5, and (b) Device 6.

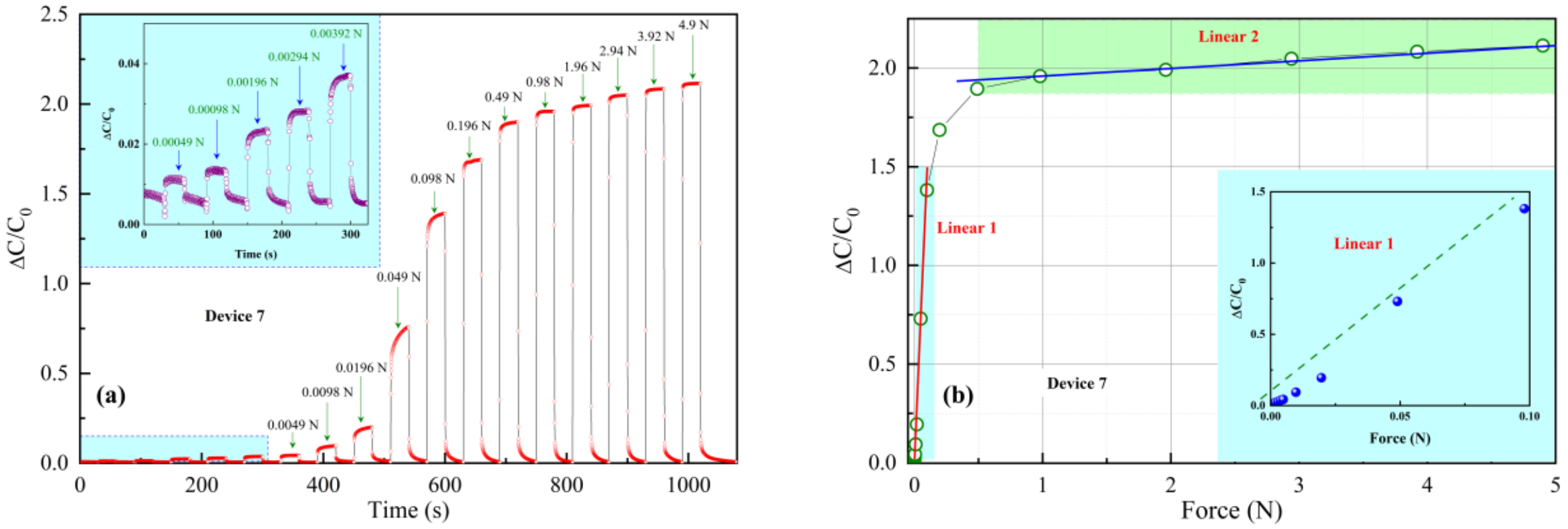

**Fig. S15**. Device 7: (a) $\Delta C/C_0$ as a function of time for different applied forces, and (b) $\Delta C/C_0$ as a function of the applied forces.

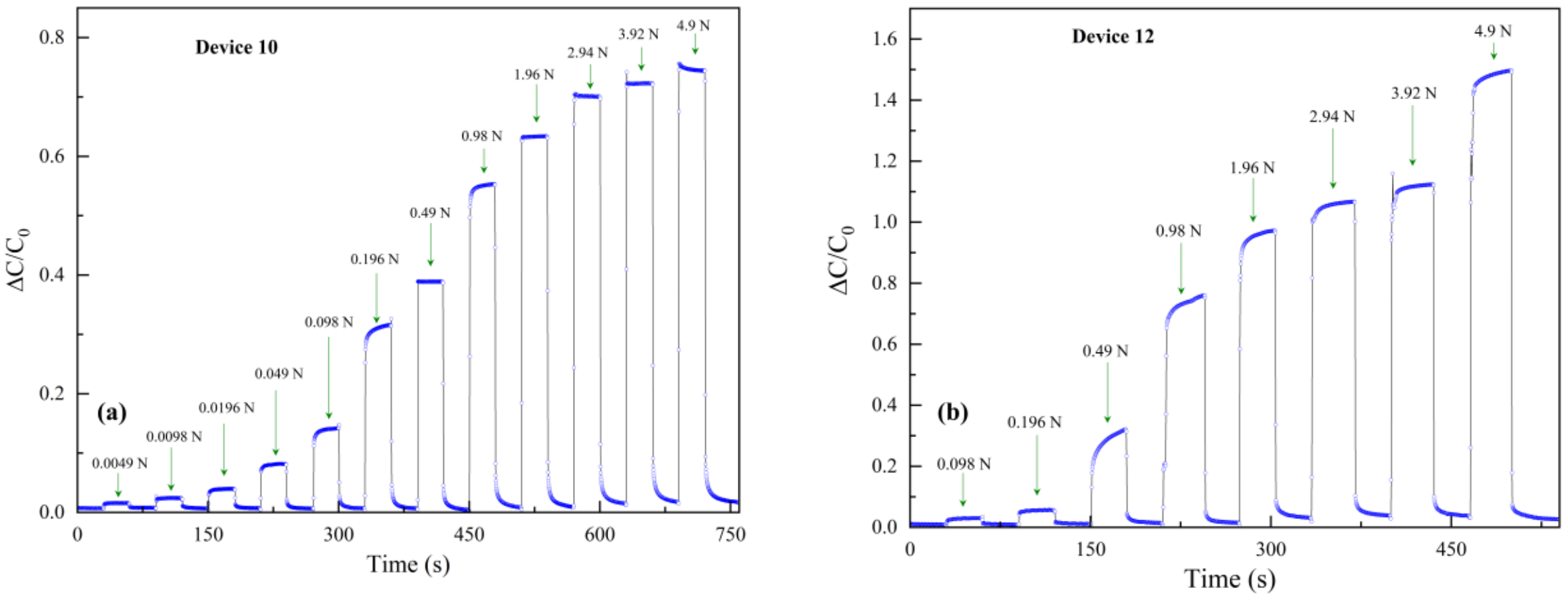

**Fig. S16**. $\Delta C/C_0$ as a function of time for different applied forces of (a) Device 10, and (b) Device 12.

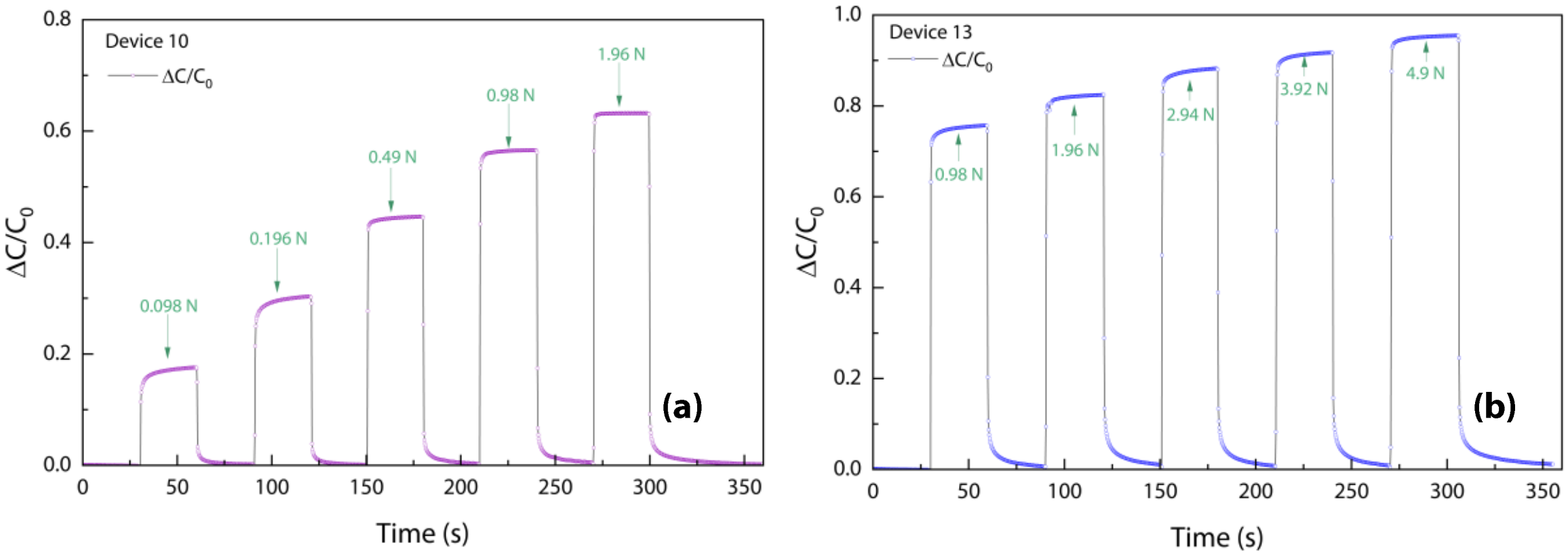

**Figure S17**. Reproducibility of the capacitive sensing response. $\Delta C/C_0$ as a function of time and for different applied forces for the independently fabricated replicate of (a) Device 10 and (b) Device 13.

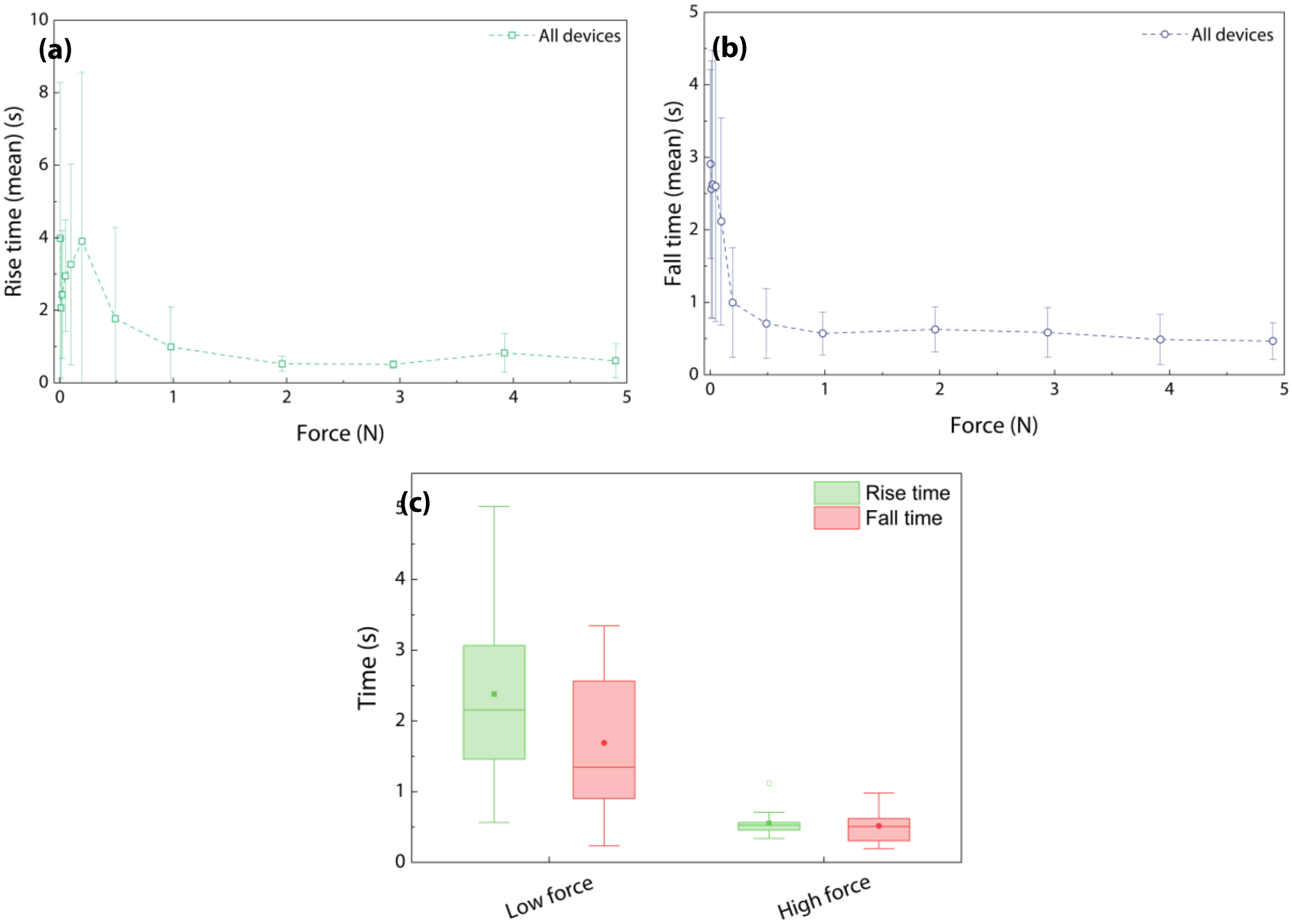

**Figure S18.** Statistical analysis of the rise and fall times of the fabricated device configurations. (a) Mean rise time and (b) mean fall time as a function of applied force. Error bars represent the standard deviation among all the tested device configurations. (c) Comparison of response times in the low-force ($< 0.5$ N) and high-force ($\geq 0.5$ N) regimes. For each device configuration, the median rise and fall times were calculated separately within each force regime. The box plots show the distributions of these device-level median values, horizontal lines represent the median, and solid squares/circles represent the mean. Differences between the two force regimes were evaluated using a paired two-sided Wilcoxon signed-rank test ($n = 13$ device configurations; $p < 0.001$ for both rise and fall times).

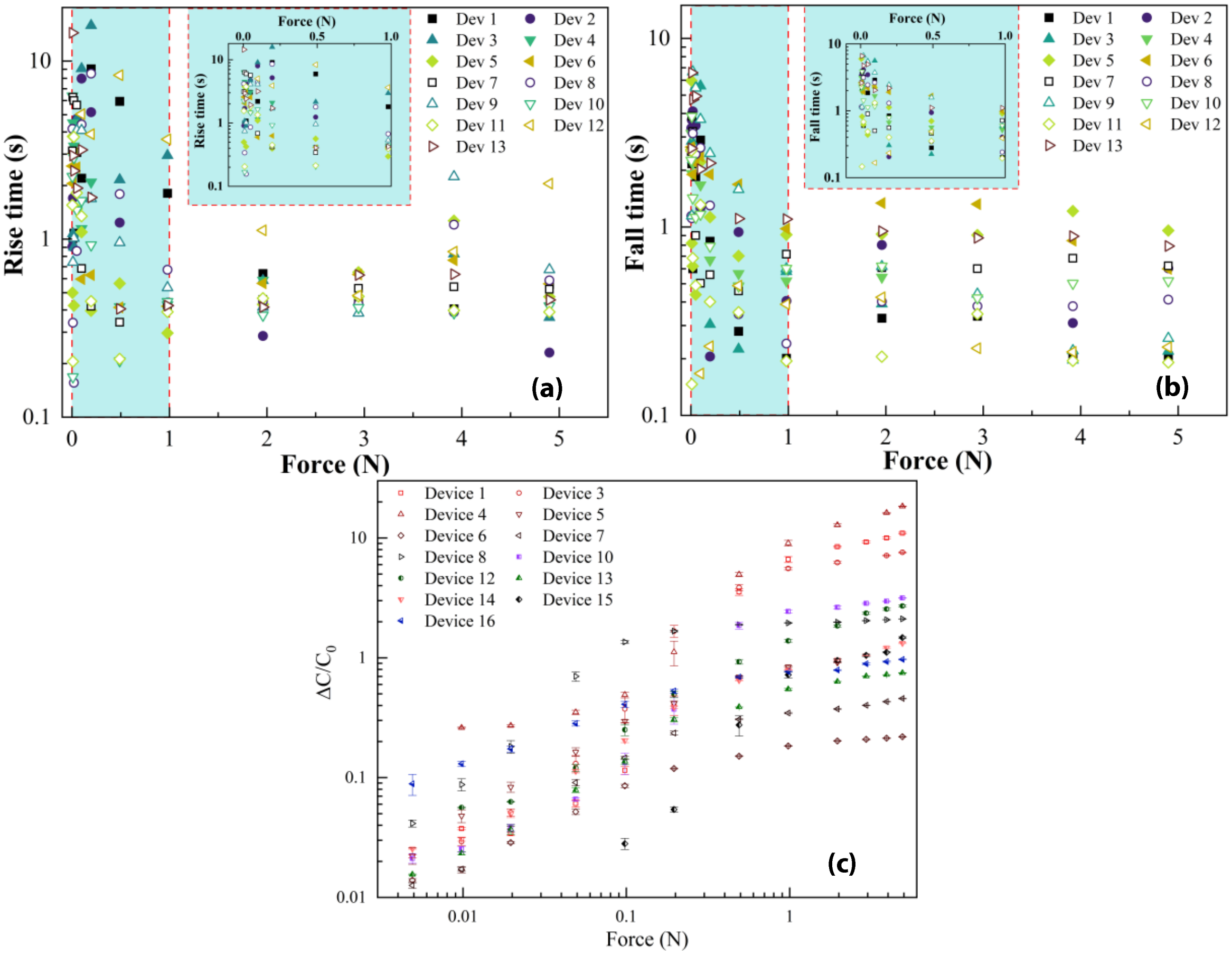

**Fig. S19**. (a) Rise time, (b) fall time and (c) $\Delta C/C_0$ as a measure of the capacitive sensing performance of all the devices at different applied forces.

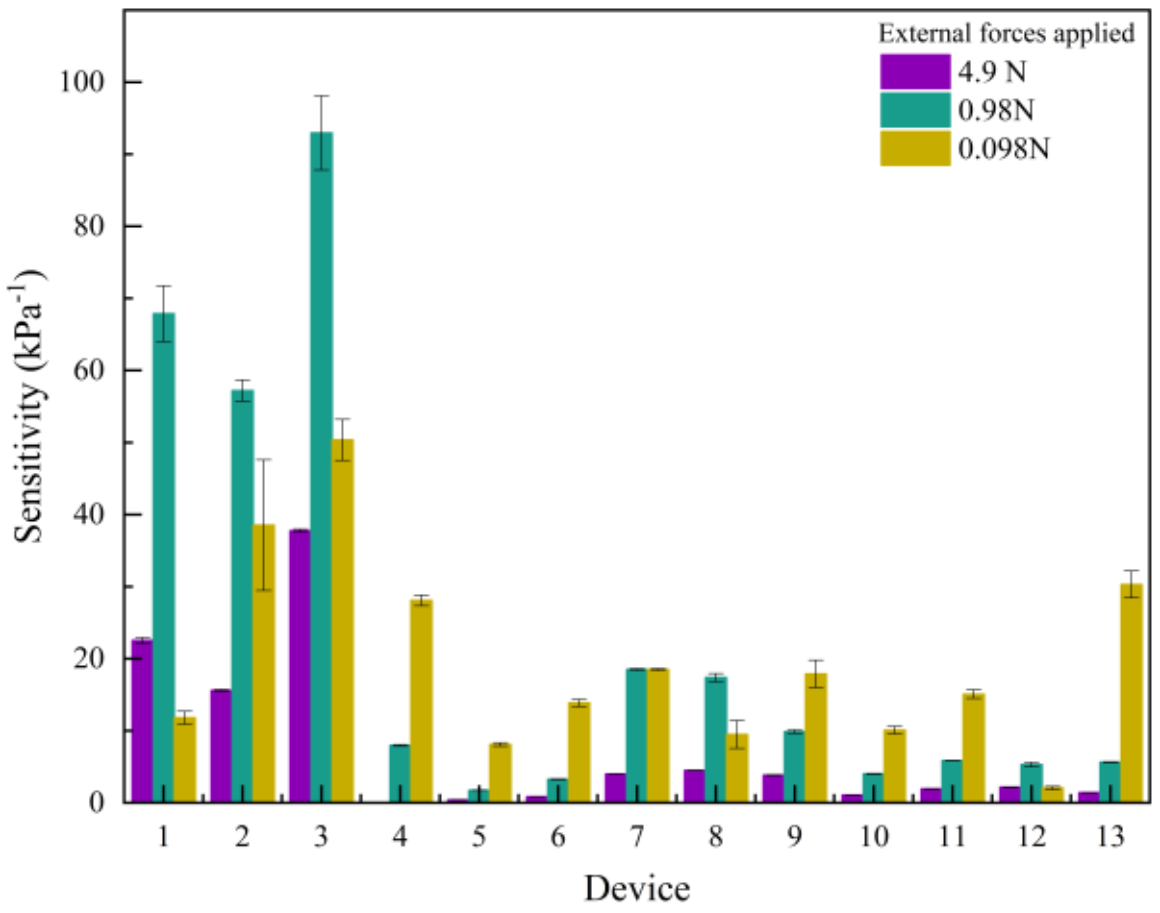

**Fig. S20**. Sensitivity (capacitive sensing: $\Delta C/C_0$) of the fabricated devices when subjected to externally applied forces of magnitudes 4.9 N (purple), 0.98 N (green), and 0.098 N (yellow), respectively.

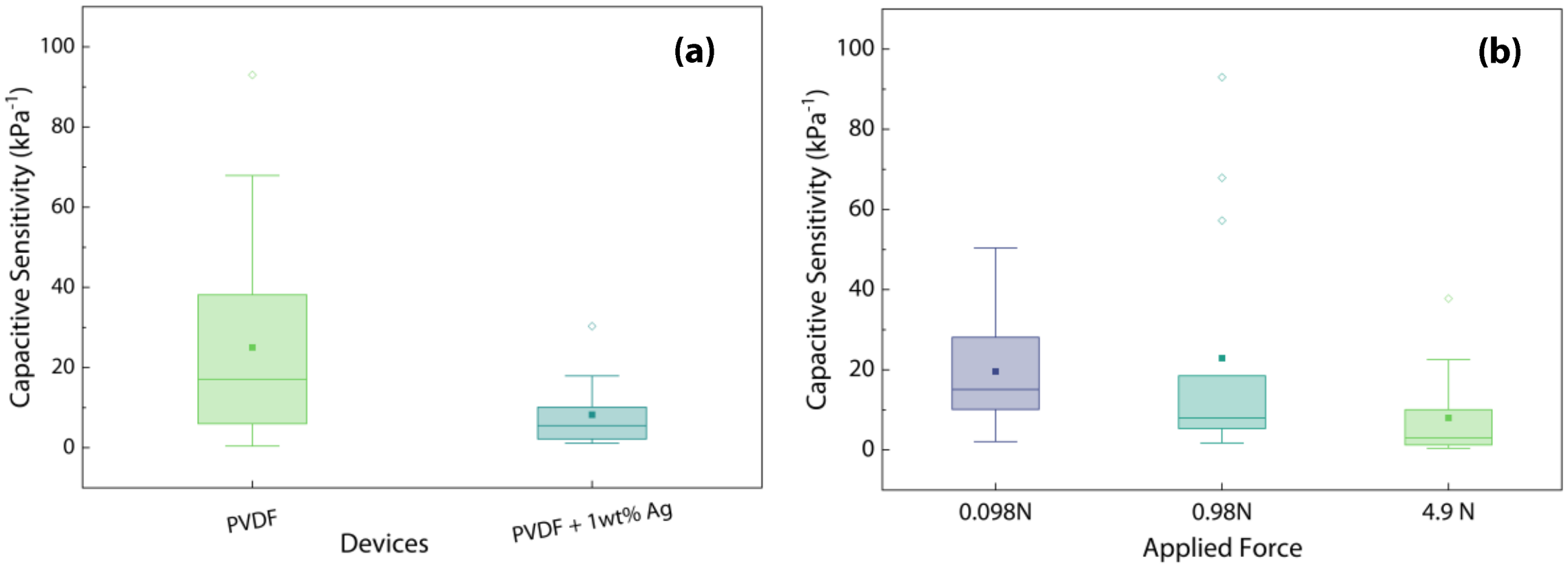

**Fig. S21**. Statistical distribution of the capacitive sensitivity of the fabricated device configurations. Capacitive sensitivity of the investigated device configurations grouped according to (a) the active material composition (PVDF and PVDF + 1 wt% Ag), and (b) applied forces of 0.098, 0.98, and 4.9 N. The horizontal lines represent the median, solid symbols represent the mean, and the open symbols indicate outliers.

## S22. Recovery error:

The capacitive sensing measurements were performed as discrete loading-unloading steps (no force → force applied → force removed/no force), we present the post-unloading recovery behaviour using a measure identified as the step-normalized recovery error:

$$Recovery\ error_i\ (\%) = \frac{|\ S_{\text{post},i} - S_{\text{pre},i}\ |}{|\ S_{\text{loaded},i} - S_{\text{pre},i}\ |} \times 100$$

where, $S_{\text{pre}}$ is the average response ($\Delta C/C_0$) immediately before loading, $S_{\text{loaded}}$ is the average plateau response ($\Delta C/C_0$) while the load is applied, and $S_{\text{post}}$ is the average response ($\Delta C/C_0$) after the load has been removed and the device has settled. The calculated recovery errors for representative devices were generally low, indicating good recovery of the sensor signal after unloading, with somewhat larger values observed at the lowest applied force.

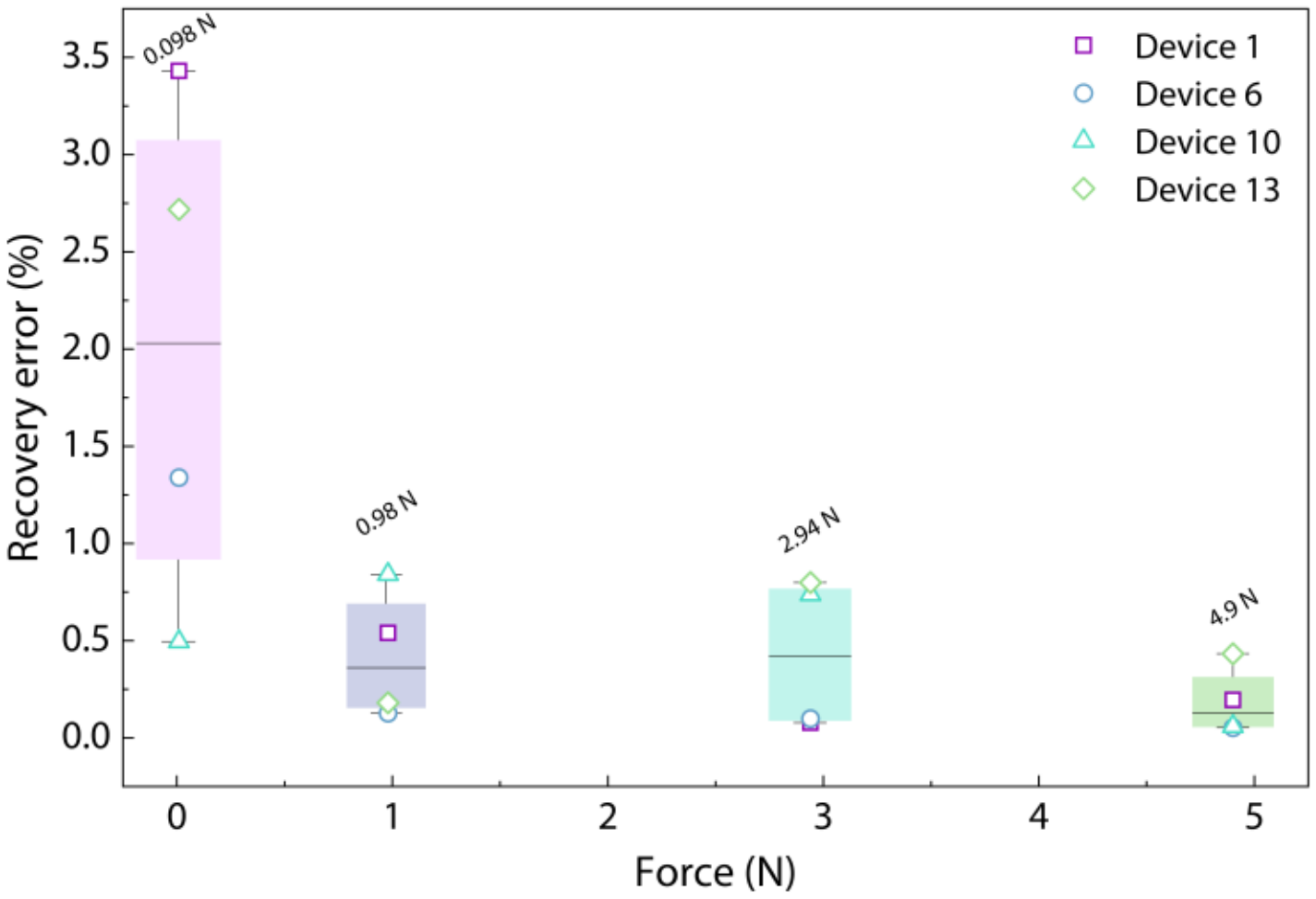

**Fig S22.** Recovery error of representative devices during loading-unloading, for Devices 1, 6, 10, and 13 at applied forces of 0.098, 0.98, 2.94, and 4.9 N. The horizontal lines represent the median, and the individual symbols represent the values for the corresponding device configurations.

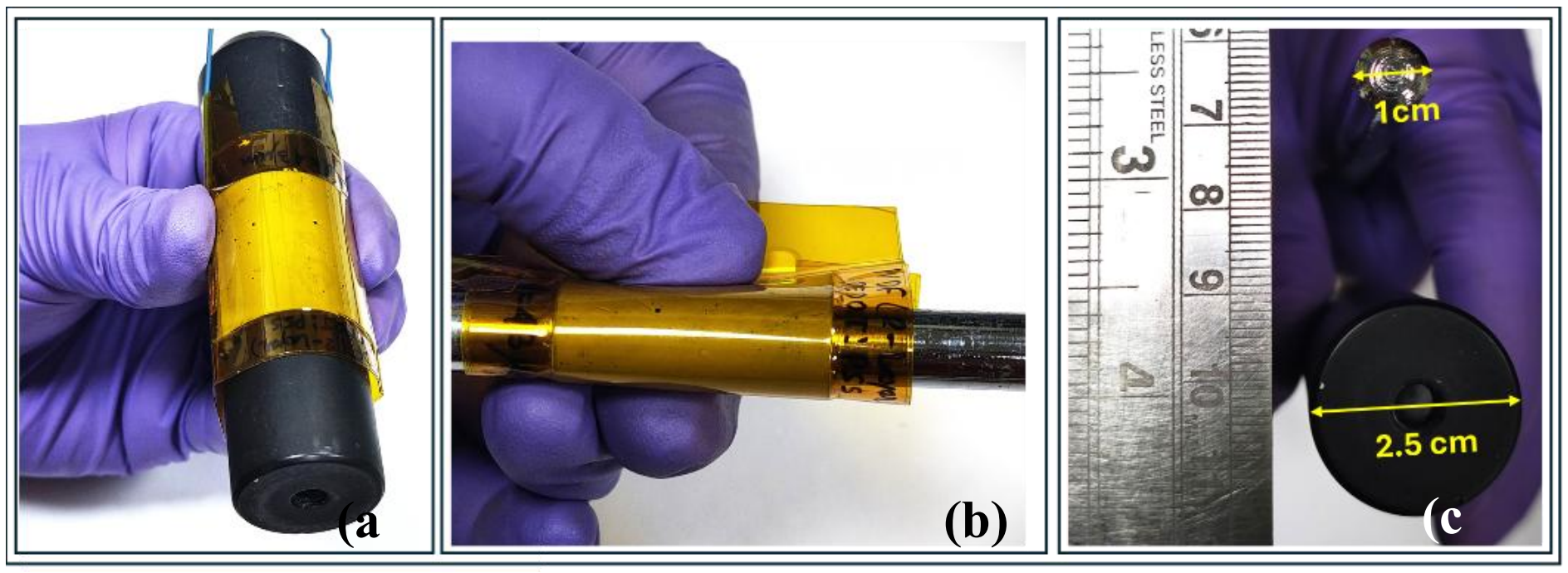

**Fig. S23**. Representative images of the FPS device’s bending behaviour while manually (by hand) wrapping over cylindrical metal beams of different diameters: (a) diameter: 2.5 cm, (b) diameter: 1 cm, and (c) a comparative image of the two cylinders along with a standard ruler for scaling.

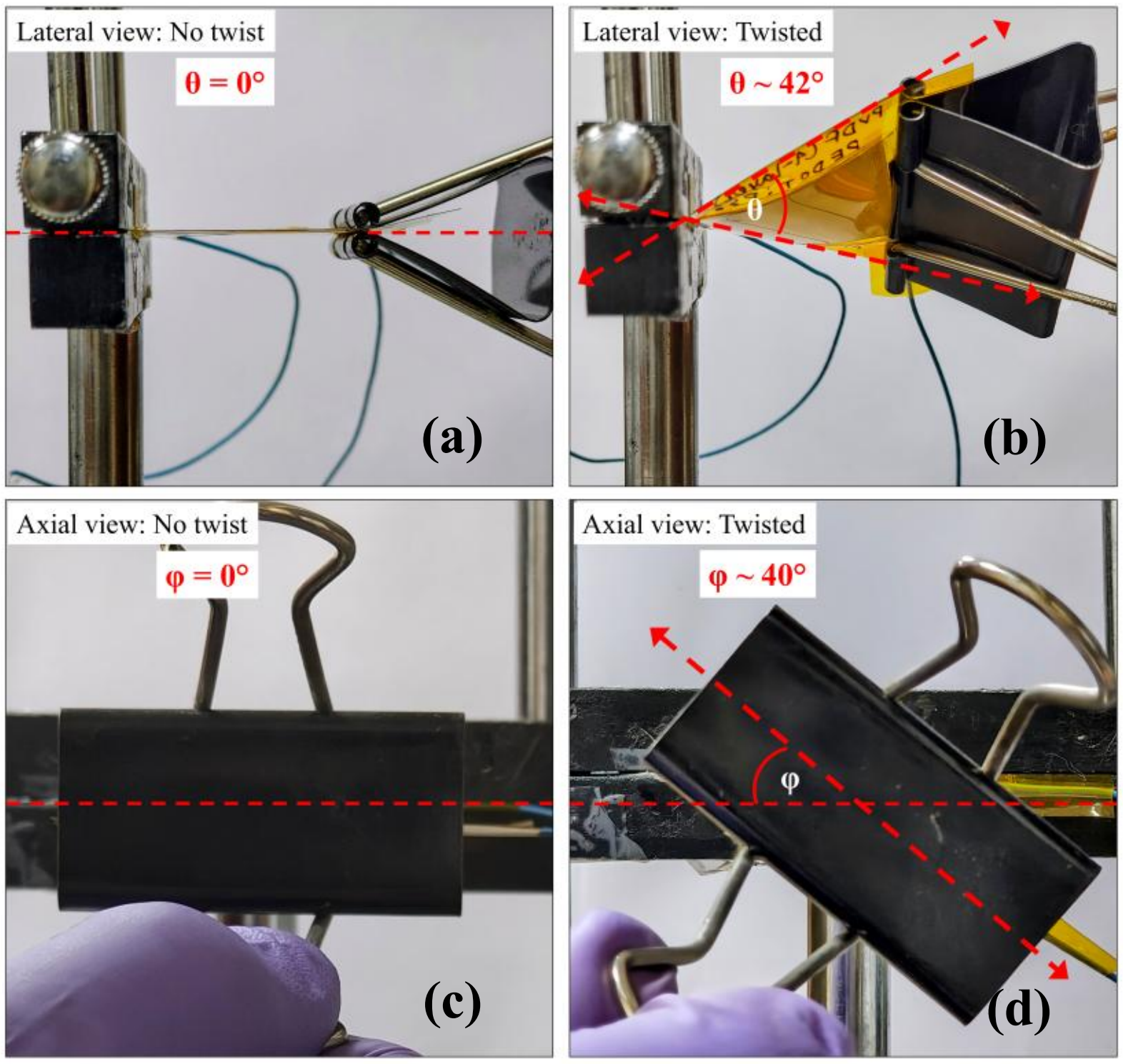

**Fig. S24**. Representative images showing the torsional flexibility of an FPS device under manual twisting: (a-b) lateral view showing an out-of-plane twisting angle ($\theta$) ~ 42°, and (c-d) axial view showing an angle $\varphi$ ~ 40° during the same twist (single process – different views).

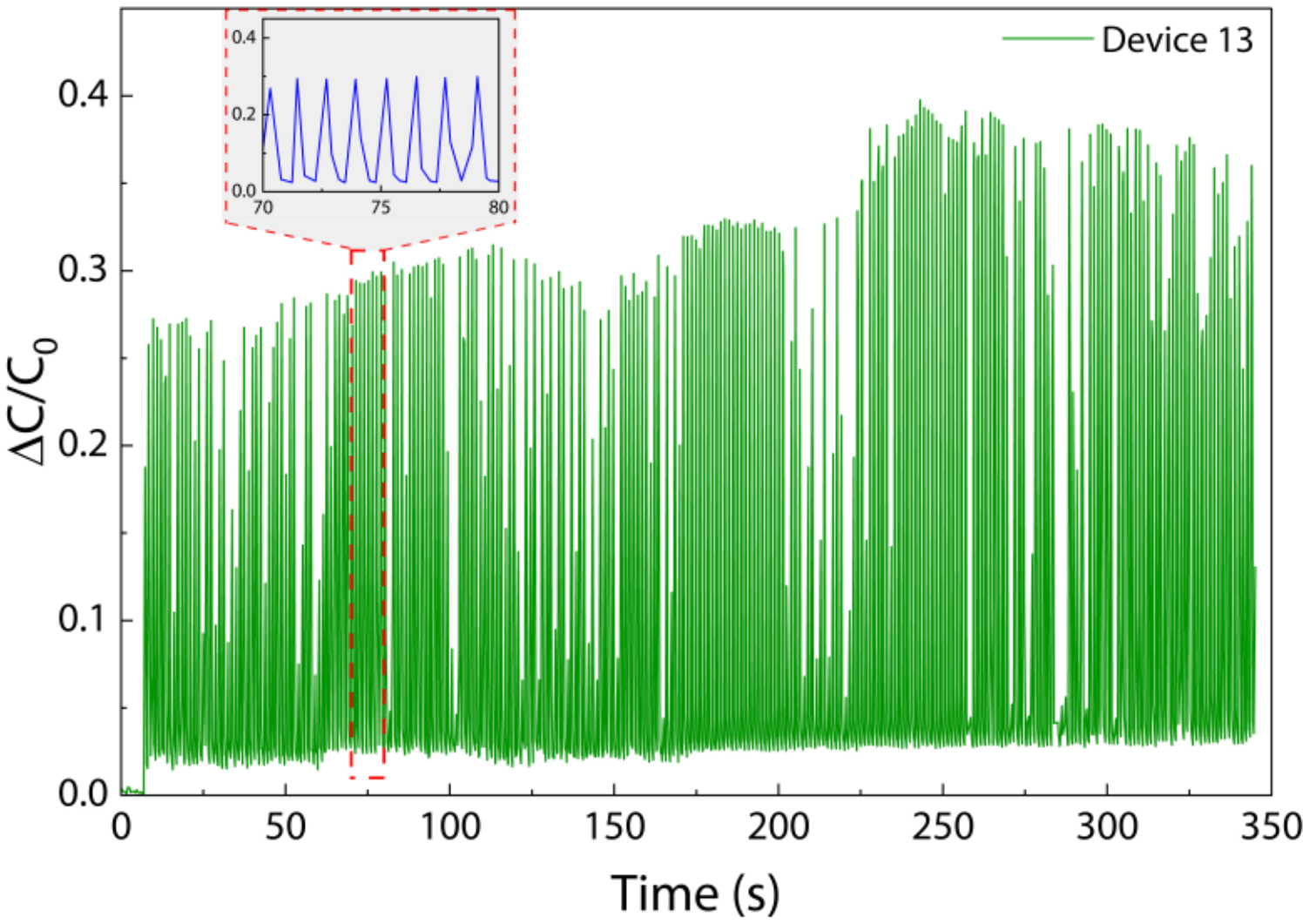

**Fig. S25**. Short-term cyclic capacitive response of Device 13. $\Delta C/C_0$ recorded during ~350 consecutive loading-unloading cycles at an applied force of ~3 N using a ZwickRoell zwickiLine universal testing machine. The inset shows an enlarged section between 70s and 80s to illustrate the individual cyclic loading-unloading responses.

**Table S1:** Direct dual-/multimode flexible pressure-sensor comparators.

| Study | Year | Modes/material | Sensitivity | Range | Response | Fabrication | Ref. |
|---|---|---|---|---|---|---|---|
| Kurnaz et al. | 2023 | Capacitive + piezoresistive; parylene C/PU/PMMA/activated carbon | 0.124 $kPa^{-1}$ (C); 0.074 $kPa^{-1}$ (R) | 0.07–1.39 kPa; 70 Pa minimum | ~0.48–0.62 s | CVD + screen printing | [R11] |
| Shen et al. | 2023 | Simultaneous capacitive + piezoresistive conductive micropillar arrays | Mode- and regime-dependent; numeric value not stated in publisher abstract | $10^{-4}$–16 kPa continuous response; <1 Pa acoustic detection; demonstrations to ~100 kPa | Broad physiological demonstrations; optimized micropillar morphology | Track-etched membrane / micropillars | [R12] |
| Huang et al. | 2024 | Capacitive-to-piezoresistive mode conversion | Mode-dependent | Up to 2000 kPa | ~120 ms | Through-hole dielectric + microstructured electrodes | [R13] |
| *Present work* | 2026 | Capacitive + resistive/contact + hybrid piezoelectric–triboelectric output; PVDF/Ag | 93 $kPa^{-1}$ (C); 29 $kPa^{-1}$ (R) | Minimum tested force 0.5 mN | Original low-force rise time 0.2–10 s | Spin coating + lamination | This work |

**Table S2:** PVDF-based self-powered sensing and energy-harvesting comparators.

| Study | Year | Material/mechanism | Voltage/current | Power metric | Fabrication/optimization | Ref. |
|---|---|---|---|---|---|---|
| Khazani et al. | 2023 | Electrospun PVDF/ZnS/carbon nano-onions PENG; self-powered pressure/motion sensing | 14 V; 35 µA | 30.15 µW $cm^{-2}$ | Electrospinning; optimized CNO loading | [R14] |
| Ma et al. | 2025 | Highly oriented PVDF/ZnO nanorods@Ag electrospun fibers; directional sensing | Sensitivity 0.52 V $N^{-1}$ | 308.1 nW $cm^{-2}$ | Electrospinning; oriented hybrid structure | [R15] |
| Hazarika et al. | 2025 | $CaCl_2$-doped, field-aligned PVDF; wireless piezoelectric sensor | >12 V | 23 µW peak power | Ion–dipole engineering + elevated-temperature field alignment | [R16] |
| Dong et al. | 2025 | BTO–PVDF/PDMS hybrid piezoelectric–triboelectric nanogenerator | 20.51 V | | 20 wt.% BTO and 7 µm film optimized. | [R17] |
| Present work | 2026 | PVDF/1 wt.% Ag + PEDOT:PSS; spacer-enabled hybrid contact-separation | ~8 $V_{PP}$; 22 µA | 71.72 mW $m^{-2}$ | Spin coating + lamination; no Ag-series optimization yet | This work |

## References

R1. P. Martins *et al.*, “Electroactive phases of poly(vinylidene fluoride): determination, processing and applications”, *Prog. Polym. Sci.*, vol. **39**, no. 4, pp. 683–706, Apr. 2014, DOI: 10.1016/j.progpolymsci.2013.07.006.

R2. S. Garain *et al.*, “Self-poled transparent and flexible UV light-emitting cerium complex–PVDF composite: a high-performance nanogenerator”, *ACS Appl. Mater. Interfaces*, vol. **7**, no. 2, pp. 1298–1307, Dec. 2015, DOI: 10.1021/am507522r.

R3. S. G. Lee *et al.*, “Enhancement of polar crystalline phase formation in transparent PVDF-$CaF_2$ composite films”, *Appl. Surf. Sci.*, vol. **390**, pp. 339–345, Dec. 2016, DOI: 10.1016/j.apsusc.2016.08.090.

R4. S. Chen *et al.*, “Enhanced dielectric constant of PVDF-based nanocomposites with one-dimensional core-shell polypyrrole/sepiolite nanofibers”, *Composites Part A*, vol. **145**, pp. 106384 (1–11), Jun. 2021, DOI: 10.1016/j.compositesa.2021.106384.

R5. B. S. Ince-Gunduz *et al.*, “Impact of nanosilicates on poly(vinylidene fluoride) crystal polymorphism: Part 1. Melt-crystallization at high supercooling”, *Polymer*, vol. **51**, no. 6, pp. 1485–1493, Mar. 2010, DOI: 10.1016/j.polymer.2010.01.011.

R6. K. Roy *et al.*, “A self-powered wearable pressure sensor and pyroelectric breathing sensor based on GO interfaced PVDF nanofibers”, *ACS Appl. Nano Mater.*, vol. **2**, no. 4, pp. 2013–2025, Mar. 2019, DOI: 10.1021/acsanm.9b00033.

R7. J. Buckley *et al.*, “Nanocomposites of poly(vinylidene fluoride) with organically modified silicate”, *Polymer*, vol. **47**, no. 7, pp. 2411–2422, Mar. 2006, DOI: 10.1016/j.polymer.2006.02.012.

R8. S. Patranabish *et al.*, “Designer peptide-PVDF composite films for high-performance energy harvesting,” *Macromol. Rapid Commun.*, vol. **43**, no. 23, pp. 2200493 (1-13), Dec. 2022, DOI: 10.1002/marc.202200493.

R9. N. A. Hoque *et al.*, “Biowaste crab shell-extracted chitin nanofiber-based superior piezoelectric nanogenerator,” *J. Mater. Chem. A*, vol. **6**, no. 28, pp. 13848–13858, Jun. 2018, DOI: 10.1039/C8TA04074E.

R10. N. A. Hoque *et al.*, “$Er^{3+}$ /$Fe^{3+}$ stimulated electroactive, visible light emitting, and high dielectric flexible PVDF film based piezoelectric nanogenerators: a simple and superior self-powered energy harvester with remarkable power density,” *ACS Appl. Mater. Interfaces*, vol. **9**, no. 27, pp. 23048–23059, Jul. 2017, DOI: 10.1021/acsami.7b08008.

R11. S. Kurnaz *et al.*, “Flexible capacitive and piezoresistive pressure sensors based on screen-printed parylene C/polyurethane composites in low-pressure range,” *Flexible and Printed Electronics*, vol. **8**, no. 3, 035015, 2023, DOI: 10.1088/2058-8585/acf774.

R12. Z. Shen *et al.*, “Capacitive–piezoresistive hybrid flexible pressure sensor based on conductive micropillar arrays with high sensitivity over a wide dynamic range,” *Materials Horizons*, vol. **10**, pp. 499–511, 2023, DOI: https://doi.org/10.1039/D2MH00892K.

R13. L. Huang *et al.*, “A flexible pressure sensor with wide detection range based on capacitive–piezoresistive dual mode conversion for human–machine interaction,” *Advanced Materials Technologies*, vol. **9**, 2301377, 2024, DOI: https://doi.org/10.1002/admt.202301377.

R14. Y. Khazani *et al.*, “Piezoelectric fibers-based PVDF–ZnS–carbon nano onions as a flexible nanogenerator for energy harvesting and self-powered pressure sensing,” *Colloids and Surfaces A: Physicochemical and Engineering Aspects*, vol. **675**, 132004, 2023, DOI: 10.1016/j.colsurfa.2023.132004.

R15. H. Ma *et al.*, “Flexible Pressure Sensor Based on Highly Oriented PVDF/ZnONRs@Ag Electrospun Fibers for Directional Sensing,” *ACS Sensors*, vol. **10**, no. 4, pp. 3033-3043, 2025, DOI:10.1021/acssensors.5c00095.

R16. D. Hazarika *et al.*, “Ion–dipole interaction and directional alignment enabled high piezoelectric property polyvinylidene fluoride for flexible electronics,” *npj Flexible Electronics*, vol. **9**, 20, 2025, DOI: 10.1038/s41528-025-00393-9.

R17. W. Dong *et al.*, “Flexible hybrid self-powered piezo-triboelectric nanogenerator based on BTO–PVDF/PDMS nanocomposites for human–machine interaction,” *Scientific Reports*, vol. **15**, 15991, 2025, DOI: 10.1038/s41598-025-00686-z.